\documentclass[10pt]{article}
\usepackage[a4paper,margin=18mm]{geometry}
\usepackage[T1]{fontenc}
\usepackage[utf8]{inputenc}
\usepackage{amsmath,amssymb,booktabs,graphicx,array,longtable}
\usepackage[hidelinks]{hyperref}
\hypersetup{pdftitle={Geometry-conditioned GaN HEMT modeling for DTCO with robust Sobolev KANs and symbolic distillation},pdfauthor={S. L. Guo and C. S. Liu}}
\usepackage{placeins}
\usepackage{float}
\newcommand{\sech}{\operatorname{sech}}

\title{Geometry-conditioned GaN HEMT modeling for DTCO with robust Sobolev KANs and symbolic distillation}
\author{S. L. Guo\thanks{Correspondence: guos1127@stu.xjtu.edu.cn} and C. S. Liu\\
\small School of Microelectronics and State Key Laboratory for Mechanical Behavior of Materials,\\
\small Xi'an Jiaotong University, Xi'an 710049, China\\
\small Key Laboratory of Micro-Nano Electronics and System Integration of Xi'an City,\\
\small Xi'an Jiaotong University, Xi'an 710049, China}
\date{}
\begin{document}
\maketitle
\begin{abstract}
Geometry-conditioned models for design--technology co-optimization must predict current and retain the electrical sensitivities needed for device selection. We develop a GaN HEMT framework that combines robust Sobolev Kolmogorov--Arnold networks (KANs) with symbolic distillation of IdVg, IdVd and threshold voltage. A seven-input B-spline source jointly models geometry, material composition and bias; asinh companding and Huber penalties stabilize transconductance and curvature supervision. Source-model evaluation achieves 95\% top-decile overlap for maximum-transconductance screening. Fully elementary transfer and output formulas retain all seven input paths with 54 edges each. On 200 reserved-test devices, their current NRMSEs are 1.47\% and 1.61\%, with every complete observed bias slice below 2\%. A six-input, 33-edge threshold formula achieves 21.67 mV RMSE on 328 extractable test curves under the original PCHIP, $+1\,\mu$A criterion. Matched geometry contrasts reproduce barrier-dependent current and threshold shifts. An auxiliary diagnostic identifies nonadditive thickness--composition dependence consistent with polarization electrostatics. These results connect derivative-aware device screening with explicit current and threshold representations for DTCO.
\end{abstract}
\section{Introduction}
Design--technology co-optimization (DTCO) requires device models that predict how geometry and material choices affect electrical behavior. In GaN high-electron-mobility transistors (HEMTs), barrier electrostatics, channel transport and access geometry jointly determine current, transconductance and output characteristics. A model must capture this coupled dependence and provide derivatives that can be used in design analysis. Emerging-device modeling places these requirements at the TCAD-to-SPICE interface\cite{li2024overview}. Process-TCAD surrogates and GaN TCAD--machine-learning frameworks also address the cost of evaluating a design space\cite{zhang2026mpnet,ji2026stacked}. Explicit formulas would make the learned dependence available for inspection alongside numerical prediction.

Machine-learning device models approach this problem in several ways. Physics-based neural networks add learned corrections to analytical structure\cite{yang2024physical}, and ANN-assisted EEHEMT models adapt GaN current representations across geometries\cite{liu2025mlhmt}. Geometry-dependent dual neural networks have been integrated with commercial SPICE simulators\cite{novkin2025dual}. Global I--V/C--V extraction and scientific machine learning infer parameters for established compact models\cite{chen2025multi,sheelvardhan2025scientific,chen2025output}; neural models also account for self-heating and non-quasi-static dynamics\cite{tung2024novel,tung2024non}. Here we examine how a flexible geometry--bias predictor can retain electrical-derivative consistency and be converted into elementary expressions.

Currents spanning several orders of magnitude complicate this conversion. Specialized ANN strategies address wide-dynamic-range current fitting\cite{chankla2025demonstration}, while explainable-AI analyses identify parameter associations\cite{hsiao2026interpreting}. Device selection also depends on slopes and curvature: threshold conventions, on-resistance and transconductance efficiency are derived from the current function. Kolmogorov--Arnold networks (KANs) place learnable univariate functions on edges, making those functions available for inspection and elementary replacement\cite{liu2024kan,liu2024kan2}. Transistor KAN studies have demonstrated symbolic replacement with recovery training\cite{novkin2026kolmogorov}. We use this structure with robust derivative supervision and task-specific formula refinement for GaN HEMTs.

Our seven-dimensional B-spline KAN takes five geometry/material descriptors and two voltages as inputs. Its joint current function supplies transconductance and curvature through differentiation, with asinh/Huber Sobolev supervision stabilizing higher-order training. Task-specific KANs yield elementary IdVg and IdVd formulas with reserved-test current NRMSEs of 1.47\% and 1.61\%, satisfying the 2\% criterion on every complete observed bias slice. A dedicated six-input threshold formula reaches 21.67 mV RMSE under a fixed $+1\,\mu$A extraction criterion. Device FoMs and screening ranks establish the source model's design utility; matched geometry contrasts and an interaction diagnostic reveal the barrier thickness--composition dependence in the explicit representations. The three symbolic tasks are presented together in Section 5, with their own output definitions and evaluation metrics.

\section{Device, dataset and normalization}
\FloatBarrier
\subsection{Physical descriptors and observed electrical tasks}
\begin{figure}[htbp]
\centering
\includegraphics[width=\textwidth,height=0.28\textheight,keepaspectratio]{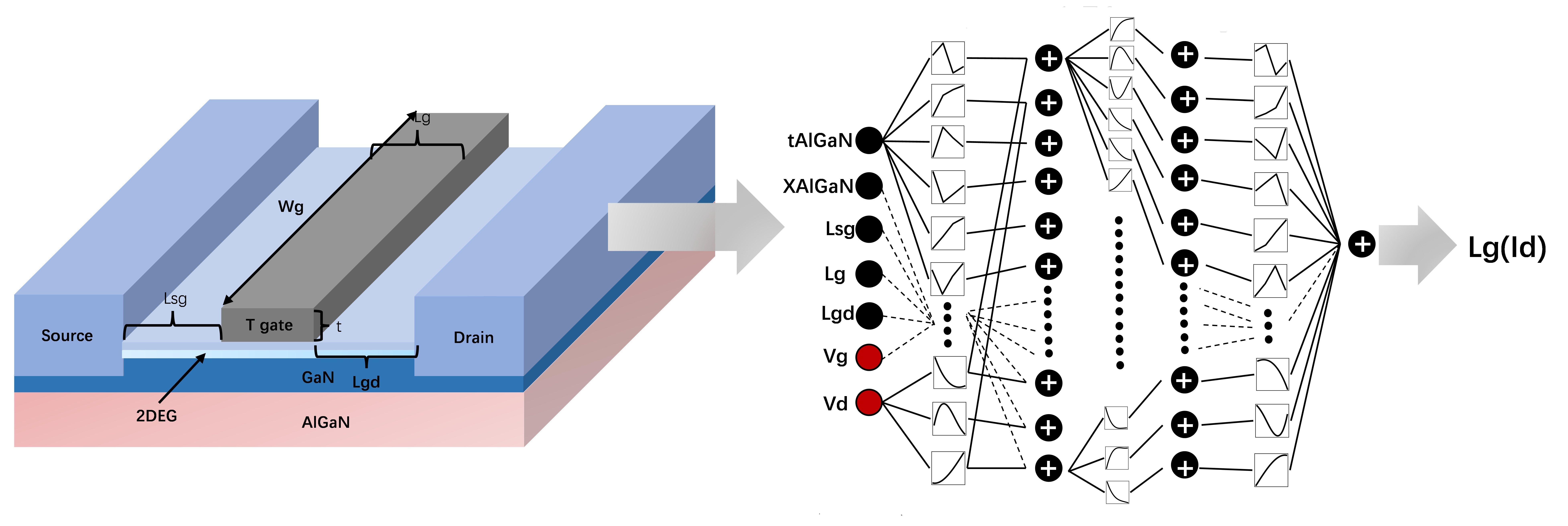}
\caption{GaN HEMT structure and geometric-parameter definitions, with the structure-conditioned source-model representation.}
\label{fig:gan_structure}
\end{figure}

The device is an AlGaN/GaN HEMT with five structural/material descriptors: barrier thickness $t_{\mathrm{AlGaN}}$, Al mole fraction $X_{\mathrm{AlGaN}}$, source--gate spacing $L_{\mathrm{sg}}$, gate length $L_g$ and gate--drain spacing $L_{\mathrm{gd}}$ (Fig.~\ref{fig:gan_structure}). Barrier thickness and composition influence two-dimensional-electron-gas density and mobility\cite{asgari2006control,sharbati2021analytical}; gate length and gate/access geometry affect current, transconductance and high-frequency performance\cite{johnson2001effect,dongfang2010gate}. All five descriptors are retained as model inputs so that geometry and material dependence are learned jointly.

We use the canonical physical vector $\mathbf x=(t_{\mathrm{AlGaN}},X_{\mathrm{AlGaN}},L_{\mathrm{sg}},L_g,L_{\mathrm{gd}},V_g,V_d)$. Supplementary Section S8 records the source implementation's input ordering, while the compact coefficient tables follow the order above. The sampled design window is $t=15$--$45$ nm, $X=0.15$--$0.35$, $L_{\mathrm{sg}}=2$--$3.5\,\mu$m, $L_g=1$--$3\,\mu$m and $L_{\mathrm{gd}}=2$--$6\,\mu$m. The geometry levels and bias sweeps define the sampled design window used for evaluation.

The current dataset contains 1,997 distinct devices, with 1,597 training, 200 validation and 200 reserved-test devices. Every curve belonging to a device remains in the same partition. Electrical record $e$ is joined to parameter record $e-1$; an electrical curve number is not a geometry identifier. The complete transfer task consists of $V_g=-9.5:0.5:1$ V at $V_d=1,10$ V, giving 44 observations per device. The output task consists of $V_d=0:0.5:15$ V at $V_g=-3,-2,-1,0,1$ V, giving 155 observations per device. Thus each validation/test partition contains 8,800 transfer and 31,000 output points. Source-model and compact-formula evaluations use their respective recorded sampling and label conventions, documented in Supplementary Sections S1 and S8.

The labels originate from ATLAS terminal exports. The compact branches preserve signed drain-port current in amperes under the original width convention, including negative and zero observations. Transfer $g_m$ and $\partial g_m/\partial V_g$ labels are aligned to their sweeps and multiplied by ten to undo the original extraction's division by ten. Output-conductance targets are obtained by differentiating a piecewise cubic Hermite interpolating polynomial (PCHIP) within each signed-current output sweep. These are current-derived conductance targets. TCAD generation and calibration determine the physical content of the training data, as illustrated by GaN interface-trap studies\cite{song2021physics}. The present modeling uses the existing ATLAS exports.

\FloatBarrier
\subsection{A shared affine normalization description}
All input coordinate transforms are summarized by
\begin{equation}
q_k^{(m)}=\operatorname{Normalization}(x_k;a_k^{(m)},b_k^{(m)})
=\frac{x_k-a_k^{(m)}}{b_k^{(m)}},\qquad b_k^{(m)}>0,
\label{eq:normalization}
\end{equation}
where $m$ identifies the source, transfer, output or threshold representation. Successive standardization, centering and affine compression can be absorbed into this form. Model-specific centers and scales retain the appropriate numerical domain at each stage. Input scaling follows established neural-training and normalization practice\cite{lecun2002efficient,ioffe2015batchnorm}; affine transformations have also improved training in physics-informed approximation\cite{mandl2023affine}. The affine map preserves every task input: seven for current and six for the extracted threshold.

\begin{figure}[htbp]
\centering
\includegraphics[width=\textwidth,height=0.30\textheight,keepaspectratio]{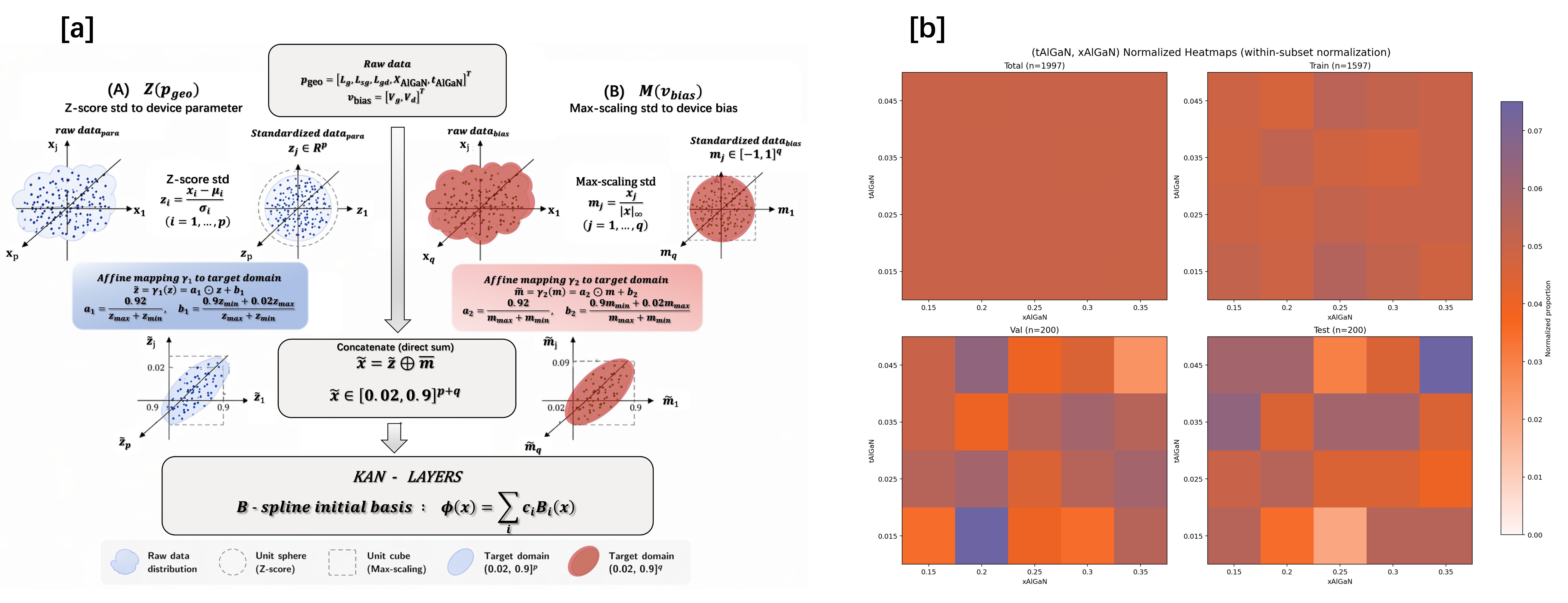}
\caption{Source preprocessing workflow and training coverage in the barrier-thickness/Al-composition plane. Input coordinates are summarized by Normalization $(x-a)/b$ in Eq.~\eqref{eq:normalization}, with model-specific scales carried into physical-voltage derivatives.}
\label{fig:gan_data_process}
\label{fig:dist_train_test}
\label{fig:data_mapping}
\end{figure}

The source model compressed its input domain to approximately $[0.02,0.9]^7$. Compact teachers used their recorded training normalization, and the printed elementary formulas absorb an additional first-edge affine transform into nominal coordinates spanning approximately $[-1,1]$. Geometry maps are shared between the two compact formulas, while voltage maps are task-specific. Every physical derivative includes the relevant $1/b_k^{(m)}$ factor, and second derivatives include products of these scales. Supplementary Section S1 retains the exact maps and raw units; machine-precision evaluators remain authoritative. Figure~\ref{fig:gan_data_process} shows the preprocessing workflow and design-plane coverage, with its coordinate convention summarized by Eq.~\eqref{eq:normalization}.

\section{From a joint B-spline source model to symbolic branches}
\FloatBarrier
\subsection{Joint source representation and current-derived derivatives}
The joint source KAN uses cubic B-spline edge functions, 20 spline intervals and widths $[7,24,12,24,1]$. With $h^{(0)}=\mathbf q$, its general layer form is
\begin{equation}
h_j^{(\ell+1)}=\sum_i\phi_{ji}^{(\ell)}(h_i^{(\ell)}),\qquad
\phi_{ji}^{(\ell)}(u)=\sum_{r=1}^{G+k}c_{ji,r}^{(\ell)}B_r^{(k)}(u).
\label{eq:source}
\end{equation}
For $G=20$ and $k=3$, the network has 768 potential edges and 17,664 spline coefficients under the source counting convention. The layer representation exposes individual univariate functions within a coupled composition, allowing their activation, sparsity and elementary approximations to be inspected. Supplementary Section S8 supplies the complete source expansions.

The source output is $M=\log_{10}(I_d^+)$ with $I_d^+=\max(I_d,\varepsilon)$ and $\varepsilon>0$. Its inverse readout is $\widehat I_d=10^{\widehat M}$ on the unclamped branch. This readout targets the positive-current dynamic range. The compact branches extend the output representation to signed terminal current through the readout below. Derivative consistency is imposed by differentiating the same physical-current readout. For a scalar latent function $H$ and readout $I=F(H)$,
\begin{equation}
I_u=F'(H)H_u,\qquad
I_{uv}=F''(H)H_uH_v+F'(H)H_{uv},
\label{eq:chain}
\end{equation}
where $u,v$ are physical coordinates. The source specialization has $F'=\ln(10)I$ and $F''=[\ln(10)]^2I$. The compact specialization is given below. Current and electrical derivatives are consequently linked by construction throughout the representation.

Source training supplements current values with $g_m=I_{V_g}$ and $\partial g_m/\partial V_g=I_{V_gV_g}$, following the value-and-derivative principle of Sobolev training\cite{czarnecki2017sobolev}. To reduce amplification of derivative spikes, the source loss combines asinh companding and Huber residual penalties:
\begin{equation}
\begin{aligned}
\mathcal L_S={}&\lambda_M\operatorname{MSE}(\widehat M,M)\\
&+\sum_{y\in\{g_m,\partial g_m/\partial V_g\}}\lambda_y
\operatorname{Huber}\!\left[\Psi_1(\widehat y;s_y)-\Psi_1(y;s_y)\right],\\
\Psi_1(y;s_y)={}&\operatorname{asinh}(y/s_y).
\end{aligned}
\label{eq:robust}
\end{equation}
The inverse-hyperbolic-sine transform is approximately linear near zero and compresses large magnitudes\cite{burbidge1988ihs,bellemare2020ihs}; Huber estimation limits the growth of outlier penalties\cite{huber1992robust}. Source scale initializations were approximately $s_{g_m}=3\times10^{-3}$ A/V and $s_{\partial g_m/\partial V_g}=3\times10^{-4}$ A/V$^2$. The mechanism controls both the dynamic range of derivative signals and the influence of extreme residuals, allowing higher-order information to guide the same current function.

\FloatBarrier
\subsection{Task-specific elementary current functions}
The compact transfer ($T$) and output ($O$) teachers each use cubic splines, five intervals and widths $7$--$5$--$4$--$1$. Their smaller task scope makes complete elementary replacement tractable. They retain all five physical descriptors and both voltages, but optimize transfer or output observations separately. Elementary functions are initialized from these numerical teachers and jointly refined against original current and derivative labels. Each branch therefore has a compact representation tailored to its electrical task.

Both compact formulas share the following factorized family, with distinct coefficients:
\begin{equation}
\begin{aligned}
U_i^{(m)}&=\eta\beta_i^{(m,1)}+\sum_{k=1}^{7}E_{ik}^{(m,1)}(q_k^{(m)}),&&i=1,\ldots,5,\\
W_j^{(m)}&=\eta\beta_j^{(m,2)}+\sum_{i=1}^{5}E_{ji}^{(m,2)}(U_i^{(m)}),&&j=1,\ldots,4,\\
H_m&=\eta\beta_1^{(m,3)}+\sum_{j=1}^{4}E_{1j}^{(m,3)}(W_j^{(m)}),\\
I_m&=F_m(H_m)=s_m\sinh[20\tanh(H_m/20)],
\end{aligned}
\label{eq:compact}
\end{equation}
where $\eta=0.01$, $s_T=10\,\mu$A and $s_O=10$ mA. Every retained edge is elementary:
\begin{equation}
E(u)=\eta\left[\sum_{k=1}^{d}a_k u^k+c\,f(\eta[Au+B])\right],
\quad f\in\{0,\tanh,S\},\quad S(z)=\frac{z}{1+\exp(-z)}.
\label{eq:edge}
\end{equation}
Missing edges are zero. Node centering, scaling and constant offsets are absorbed into this representation. All coefficients and offsets appear in Supplementary Sections S5--S6; no residual spline or trained-network invocation is needed. The signed outer map accommodates both current signs and provides a smooth physical-current function.

The relevant derivatives follow Eq.~\eqref{eq:chain}: $g_m=F_T'H_{T,V_g}$, $g_{\mathrm{ds}}=F_O'H_{O,V_d}$ and $\partial g_m/\partial V_g=F_T''H_{T,V_g}^2+F_T'H_{T,V_gV_g}$. Supplementary Section S7 gives the explicit outer derivatives and reconstruction check. Differentiation uses physical voltages after all normalization factors are included. The derivative targets refine the same coefficients that determine current.

\FloatBarrier
\subsection{Electrical objectives, pruning and acceptance}
The compact objectives, retained during symbolic-coefficient refinement, are
\begin{equation}
\begin{aligned}
\mathcal L_T&=0.99\mathcal L_{\rm lin}+0.01\mathcal L_{\rm log}
+0.10\mathcal L_{g_m}+0.01\mathcal L_{\partial g_m/\partial V_g},\\
\mathcal L_O&=0.99\mathcal L_{\rm lin}+0.01\mathcal L_{\rm log}
+0.10\mathcal L_{g_{\rm ds}}.
\end{aligned}
\label{eq:loss}
\end{equation}
The linear term is device-weighted signed-current MSE normalized by fixed training current RMS squared; it includes negative and zero labels. The logarithmic term uses the truth mask $I_d>I_0=10^{-10}$ A and residual $[\operatorname{asinh}(\widehat I_d/I_0)-\operatorname{asinh}(I_d/I_0)]/\ln10$, with Huber threshold 2. This signed continuation approaches a log-ratio residual at reliable positive currents while retaining wrong-sign predictions in the penalty. Derivative residuals use their own fixed training RMS and Huber threshold 1. The coefficients combine complementary current error scales and task-relevant derivative penalties. Their realized loss contributions and the source/compact objective definitions are recorded in Supplementary Section S3.

Architecture and function-library selection use validation devices. Effective edge-coefficient L1 regularization uses $\lambda=10^{-4}$ for 1,000 transfer or 1,200 output updates. Edge ranking combines training effective-activation RMS and electrical-loss mask-sensitivity ranks, calibrated on 8,192 training points. Progressive masking preserves an input-to-output path for every descriptor. Recovery uses the same electrical objectives with L1 off for 1,000 transfer or 1,800 output updates per stage. Surviving functions are replaced by elementary candidates and their coefficients jointly refined for 12,000 transfer or 10,000 output updates; the selected transfer formula receives 2,000 additional updates. Training was performed on GPU0, an NVIDIA RTX 5090 D. The source-data protocols retain the selected checkpoints and stage budgets.

Acceptance uses $\operatorname{NRMSE}_y=\sqrt{\sum_nw_n(\widehat y_n-y_n)^2/\sum_nw_n}/R_{y,\rm train}$, with equal total device weighting and fixed training RMS $R_{y,\rm train}$. The current criterion is at most 2\% overall and on every complete observed bias slice. Every slice uses the same task-wide current normalizer. The criterion applies to aggregate current on the defined slices; derivative and individual-device diagnostics are reported separately. Complexity is compared among validation-passing candidates, and the formulas are frozen before reserved-test evaluation. Device-bootstrap bounds use 1,000 resamples conditional on the frozen formula. The scaled two-decimal printing approximation is audited separately from full-precision inference.

\section{Results}
\FloatBarrier
\subsection{The joint source captures current and derivative structure}
\begin{figure}[htbp]
\centering
\includegraphics[width=\textwidth,height=0.28\textheight,keepaspectratio]{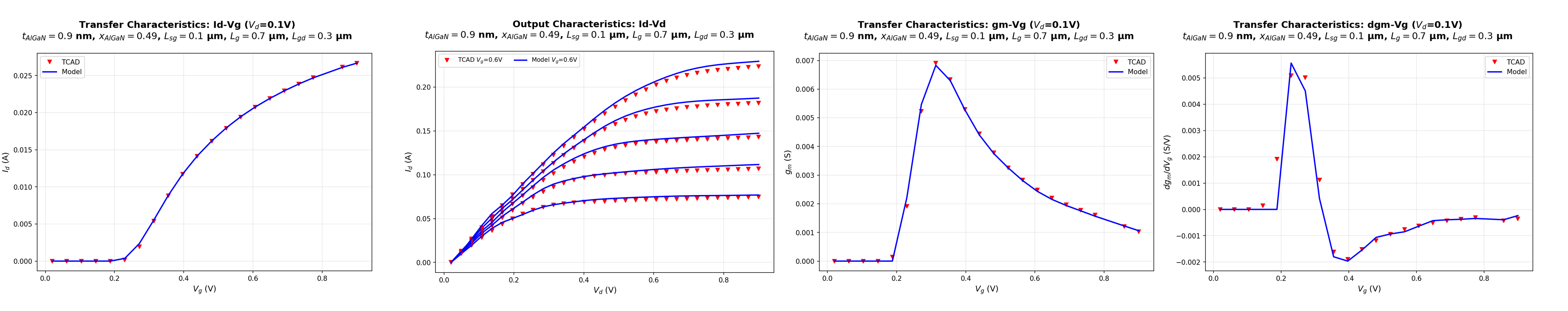}
\caption{Joint-source prediction of transfer current, output current, transconductance and transfer curvature for a representative device. Current and derivative trajectories are obtained from the same positive-current source function and compared with TCAD samples.}
\label{fig:typical_fit}
\end{figure}

The joint KAN follows the TCAD transfer-current, output-current, transconductance and curvature trajectories in the representative case (Fig.~\ref{fig:typical_fit}), including the transconductance peak and its subsequent decay. All four curves come from the same differentiable source function. The current response and its local sensitivity structure are therefore available together for screening and symbolic analysis.

\begin{figure}[htbp]
\centering
\includegraphics[width=\textwidth,height=0.28\textheight,keepaspectratio]{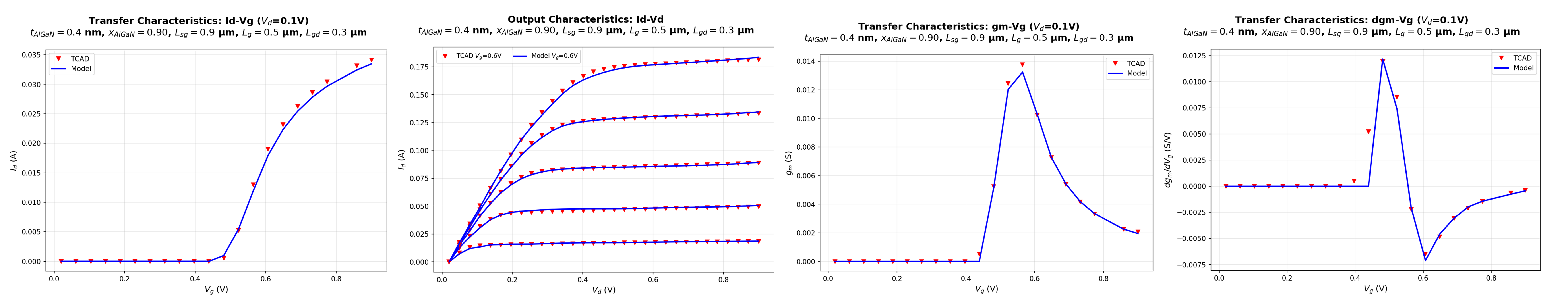}
\caption{Joint-source current and derivative predictions for the demanding structural/material configuration labeled high doping in the source record. All four electrical responses are compared with the displayed TCAD samples. Configuration notes are given in Supplementary Section S8.}
\label{fig:high_doping_fit}
\end{figure}

In the demanding structural/material case labeled high doping in the source record, the current trajectories and derivative shapes also remain close to the displayed TCAD curves (Fig.~\ref{fig:high_doping_fit}). These two cases have substantially different response profiles. Supplementary Section S8 records the configuration provenance and source-evaluation conventions.

\begin{figure}[htbp]
\centering
\includegraphics[width=\textwidth,height=0.32\textheight,keepaspectratio]{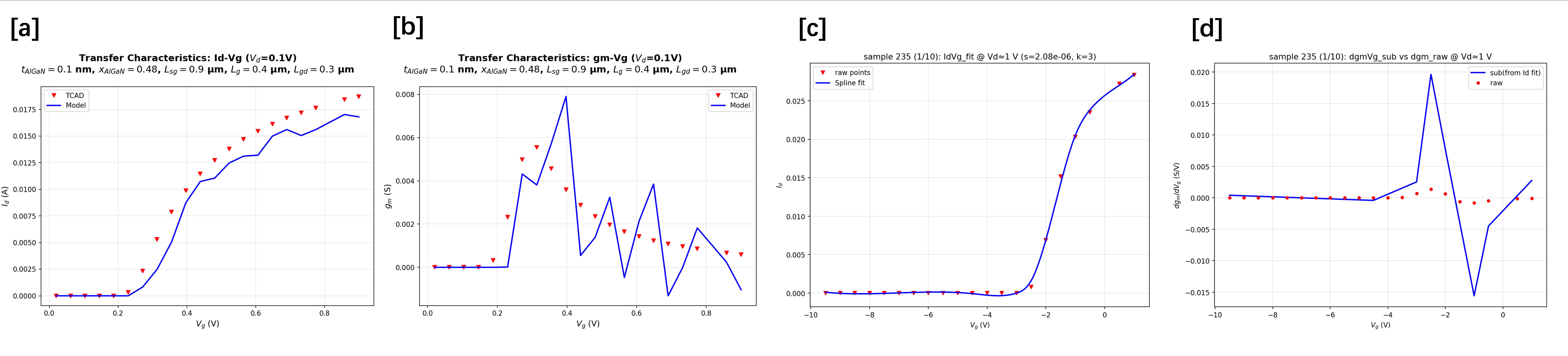}
\caption{Robust source-model derivative supervision. The asinh-companding panels compare derivative fluctuations with and without signal compression. The PCHIP panels compare current-trajectory agreement with derivative-shape agreement, motivating simultaneous current and higher-order supervision. Source-protocol provenance is summarized in Supplementary Section S8.}
\label{fig:ablation_psi_mapping}
\end{figure}

The source ablation shows why the derivative residuals need scale control. Without compression, derivative terms exhibit spikes and rapid fluctuations; asinh companding reduces their influence on the fitted response (Fig.~\ref{fig:ablation_psi_mapping}). In the PCHIP comparison, closely matching current trajectories have different derivative shapes. Equation~\eqref{eq:robust} addresses both observations by including derivative information in the fit and controlling its residual scale. Higher-order supervision constrains the shape of the same current function.

\begin{figure}[htbp]
\centering
\includegraphics[width=\textwidth,height=0.21\textheight,keepaspectratio]{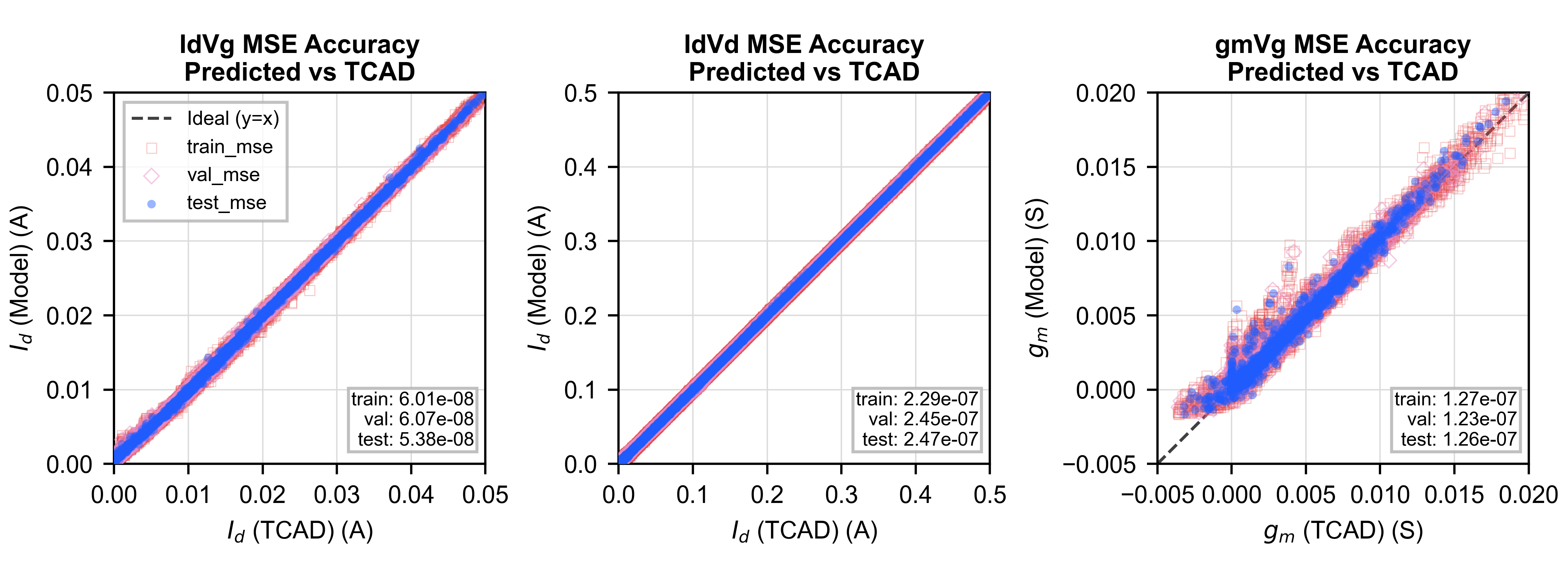}
\\[2pt]{\small(a) Original train/validation/test display before sparsification.}
\includegraphics[width=\textwidth,height=0.18\textheight,keepaspectratio]{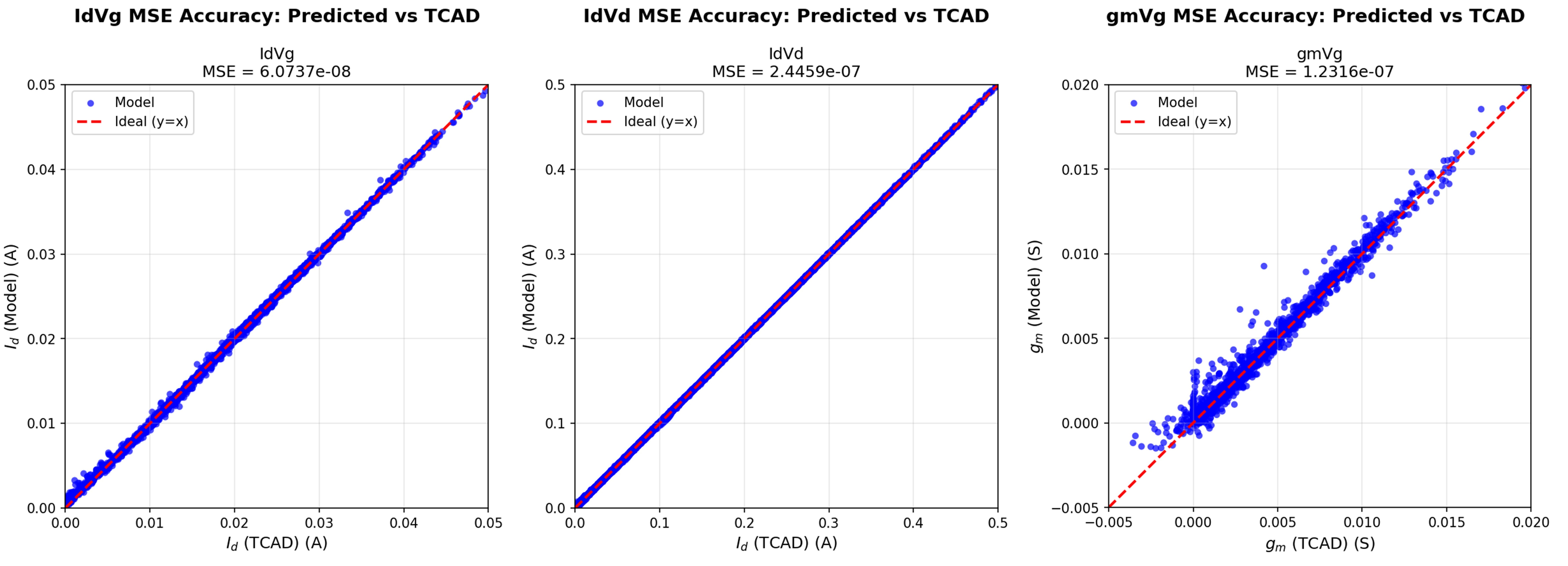}
\\[2pt]{\small(b) Additional original pre-sparsification display.}
\includegraphics[width=\textwidth,height=0.18\textheight,keepaspectratio]{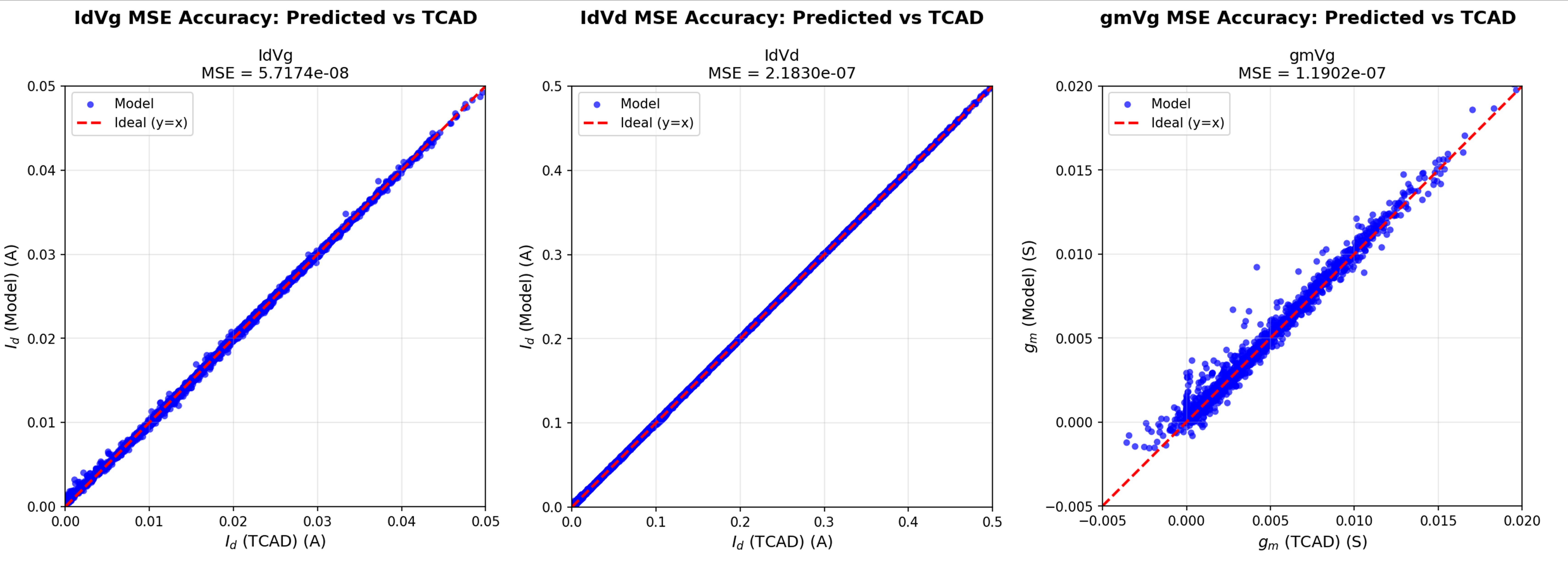}
\\[2pt]{\small(c) Original post-sparsification display.}
\caption{Source-model predicted-versus-TCAD scatter records before and after sparsification. Panel (a) displays train/validation/test records; panel (b) provides the additional before-sparsification view; panel (c) displays the after-sparsification record. Original annotations are retained. The before triplet in the source summary is validation despite its original test annotation; split and sampling conventions are documented with Table~\ref{tab:mse_sparsity} and Supplementary Section S8.}
\label{fig:testset_generalization}\label{fig:beforspars}\label{fig:afterspars}
\end{figure}

Moderate sparsification preserves the source response in the before/after scatter records (Fig.~\ref{fig:testset_generalization}). The reported after-sparsification MSEs are $5.7174\times10^{-8}$, $2.1830\times10^{-7}$ and $1.1902\times10^{-7}$ for transfer current, output current and transconductance, respectively (Table~\ref{tab:mse_sparsity}). The before triplet is validation in the exported summary. The table therefore records source checkpoints with their original partition annotations; a paired test estimate has not been reconciled. Supplementary Section S8 gives the details. The sparse source retains an inspectable response, while task-specific teachers provide the smaller networks used for elementary conversion.

\begin{table}[t]
\centering
\caption{Source checkpoint MSE records before and after sparsification. The before row is validation in the exported summary; the after row retains its original test annotation. Split reconciliation is documented in Supplementary Section S8. Units are A$^2$ for current and (A/V)$^2$ for transconductance.}
\label{tab:mse_sparsity}
\scriptsize
\setlength{\tabcolsep}{6pt}
\begin{tabular}{lccc}
\hline
Model status &
$\mathrm{MSE}_{I_d\text{--}V_g}$ &
$\mathrm{MSE}_{I_d\text{--}V_d}$ &
$\mathrm{MSE}_{g_m\text{--}V_g}$ \\
\hline
Before (export: validation) &
$6.0737\times10^{-8}$ &
$2.4459\times10^{-7}$ &
$1.2316\times10^{-7}$ \\
After (original label: test) &
$5.7174\times10^{-8}$ &
$2.1830\times10^{-7}$ &
$1.1902\times10^{-7}$ \\
\hline
\end{tabular}
\end{table}

\FloatBarrier
\subsection{Derivative-aware modeling preserves device-screening information}
\begin{figure}[htbp]
\centering
\includegraphics[width=\textwidth,height=0.29\textheight,keepaspectratio]{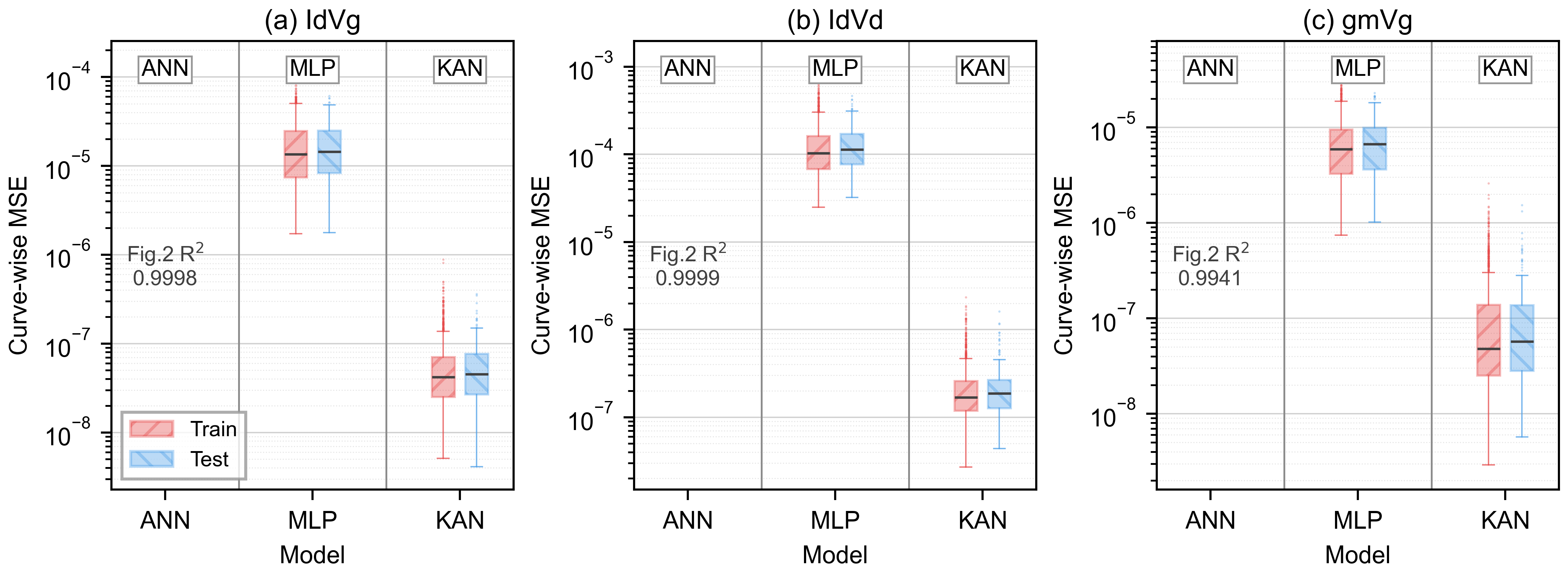}
\caption{Source-evaluation current and transconductance errors for the MLP and Sobolev-KAN models. The ANN-assisted EEHEMT annotations report published aggregate $R^2$ references. Model/partition conventions are specified in Supplementary Section S8; this comparison concerns the source models.}
\label{fig:model_mse_comparison}
\end{figure}

In the source evaluation, Sobolev-KAN has lower curve-wise MSE than the evaluated MLP for transfer current, output current and transconductance (Fig.~\ref{fig:model_mse_comparison}). The ANN-assisted EEHEMT comparison uses its published aggregate $R^2$ values\cite{liu2025mlhmt}. We also evaluate device-screening metrics extracted jointly from current and slope to assess whether the curve agreement preserves useful design information.

\begin{figure}[htbp]
\centering
\includegraphics[width=\textwidth,height=0.28\textheight,keepaspectratio]{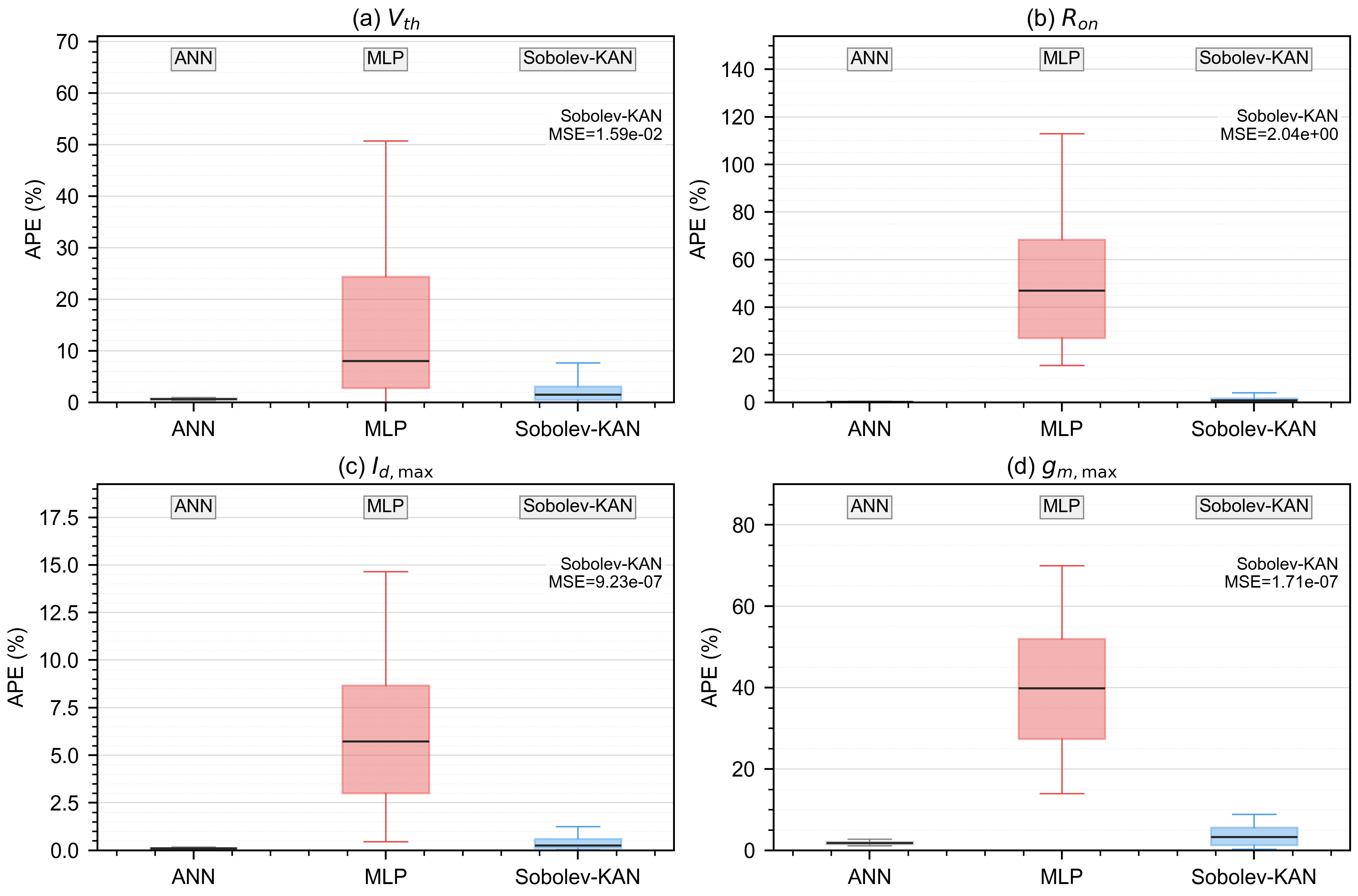}
\caption{Device-level source-evaluation FoM distributions. MLP and KAN boxes summarize device-error records. ANN boxes are schematic illustrations constructed from literature Table 4 aggregate RMSE; its maximum-transconductance panel uses transfer-current RMSE as a proxy. These literature illustrations are not measured per-device APE distributions. The source-evaluation table reports the evaluated MLP/KAN metrics.}
\label{fig:fom_comparison}
\end{figure}

The source-model threshold-voltage RMSE is 0.126 V and its on-resistance RMSE is 1.43 $\Omega$, compared with 1.018 V and 41.93 $\Omega$ for the evaluated MLP (Table~\ref{tab:fom_gmid_validation}). Maximum-transconductance RMSE is $4.139\times10^{-4}$ A/V versus $4.148\times10^{-3}$ A/V. These quantities depend on both current and its local slope. Threshold uses the recorded $g_m$ tangent convention; on-resistance is fitted to positive-current output points with $0.6\leq V_d\leq3.0$ V at the highest gate bias. Table~\ref{tab:fom_gmid_validation} also reports inference time. Figure~\ref{fig:fom_comparison} shows the device-error distributions, with schematic literature ANN boxes constructed from aggregate RMSE and identified in the caption.

\begin{table}[t]
\centering
\caption{Source-evaluation device FoMs and prediction time on the parameterpred set. RMSE units: V, ohm, A and A/V in the four FoM columns; current/derivative MSE uses squared physical units.}
\label{tab:fom_gmid_validation}
\scriptsize
\setlength{\tabcolsep}{4pt}
\resizebox{\textwidth}{!}{\begin{tabular}{lcccccccc}
\hline
Model & $V_{th}$ RMSE & $R_{on}$ RMSE & $I_{d,\max}$ RMSE & $g_{m,\max}$ RMSE & IdVg MSE & IdVd MSE & gmVg MSE & Time (ms/device) \\
\hline
MLP & $1.018\times10^{0}$ & $4.193\times10^{1}$ & $1.589\times10^{-2}$ & $4.148\times10^{-3}$ & $1.791\times10^{-5}$ & $1.262\times10^{-4}$ & $6.619\times10^{-6}$ & 1.028 \\
Sobolev-KAN & $1.259\times10^{-1}$ & $1.430\times10^{0}$ & $9.608\times10^{-4}$ & $4.139\times10^{-4}$ & $5.380\times10^{-8}$ & $6.681\times10^{-7}$ & $1.259\times10^{-7}$ & 6.257 \\
\hline
\end{tabular}}
\end{table}

\begin{figure}[htbp]
\centering
\includegraphics[width=\textwidth,height=0.31\textheight,keepaspectratio]{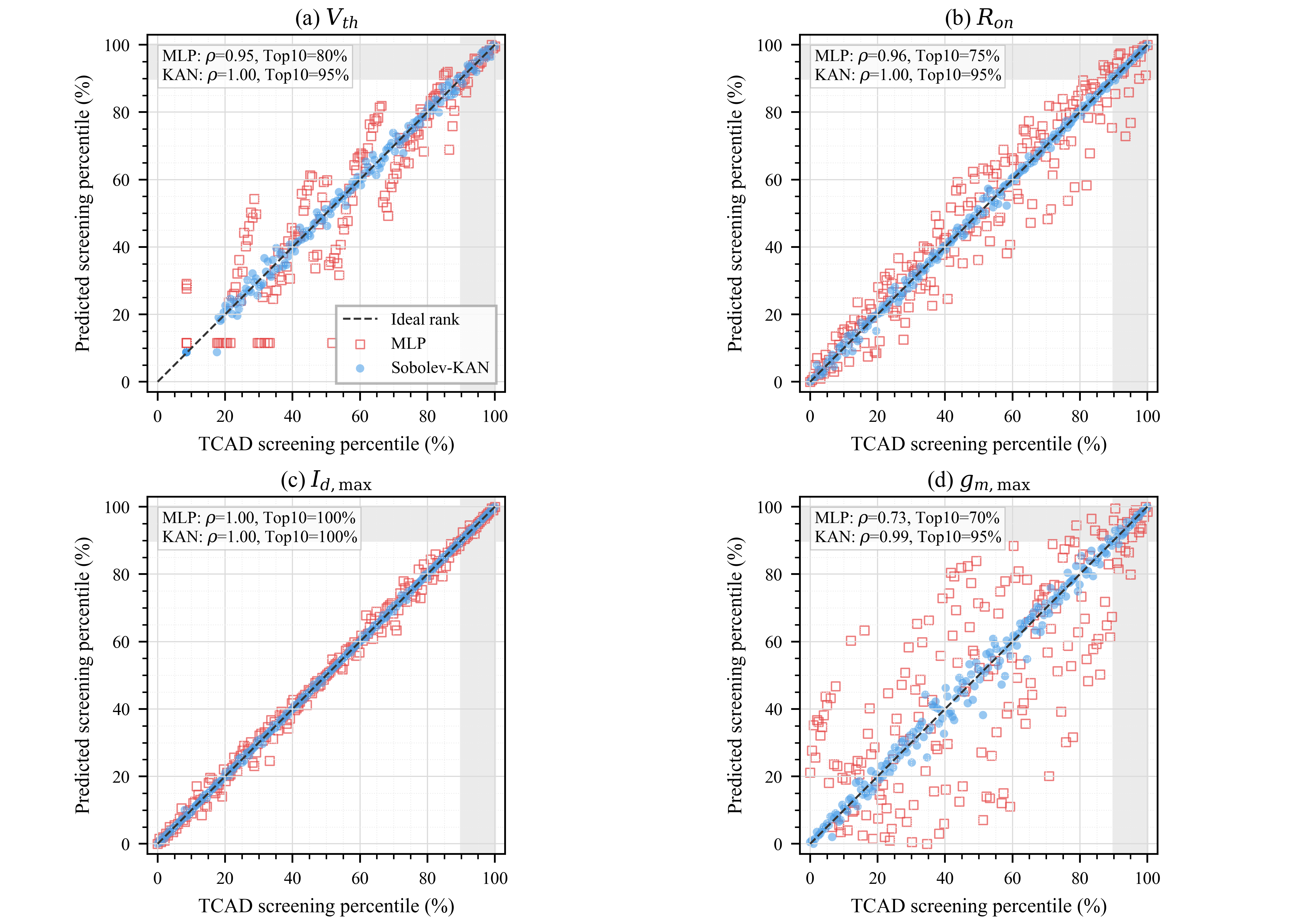}
\caption{Source-model preservation of device-screening order. Higher percentiles favor larger threshold, maximum current and maximum transconductance, and smaller on-resistance. Top10 denotes overlap with the TCAD top decile. The source ranking table is provided in Supplementary Section S8.}
\label{fig:fom_rank_consistency}
\end{figure}

For maximum-transconductance screening, the source KAN recovers 95\% of the TCAD top decile, compared with 70\% for the MLP (Fig.~\ref{fig:fom_rank_consistency}). Spearman correlation is 0.995 versus 0.735, and rank MAE is 2.12\% versus 16.83\%. Top-decile overlap is 95\% for threshold and on-resistance and 100\% for maximum current. The model therefore preserves candidate ordering under these screening objectives. Higher percentiles favor larger threshold, maximum current and transconductance, and smaller on-resistance; all rank results are listed in Supplementary Section S8.

\begin{figure}[htbp]
\centering
\includegraphics[width=\textwidth,height=0.28\textheight,keepaspectratio]{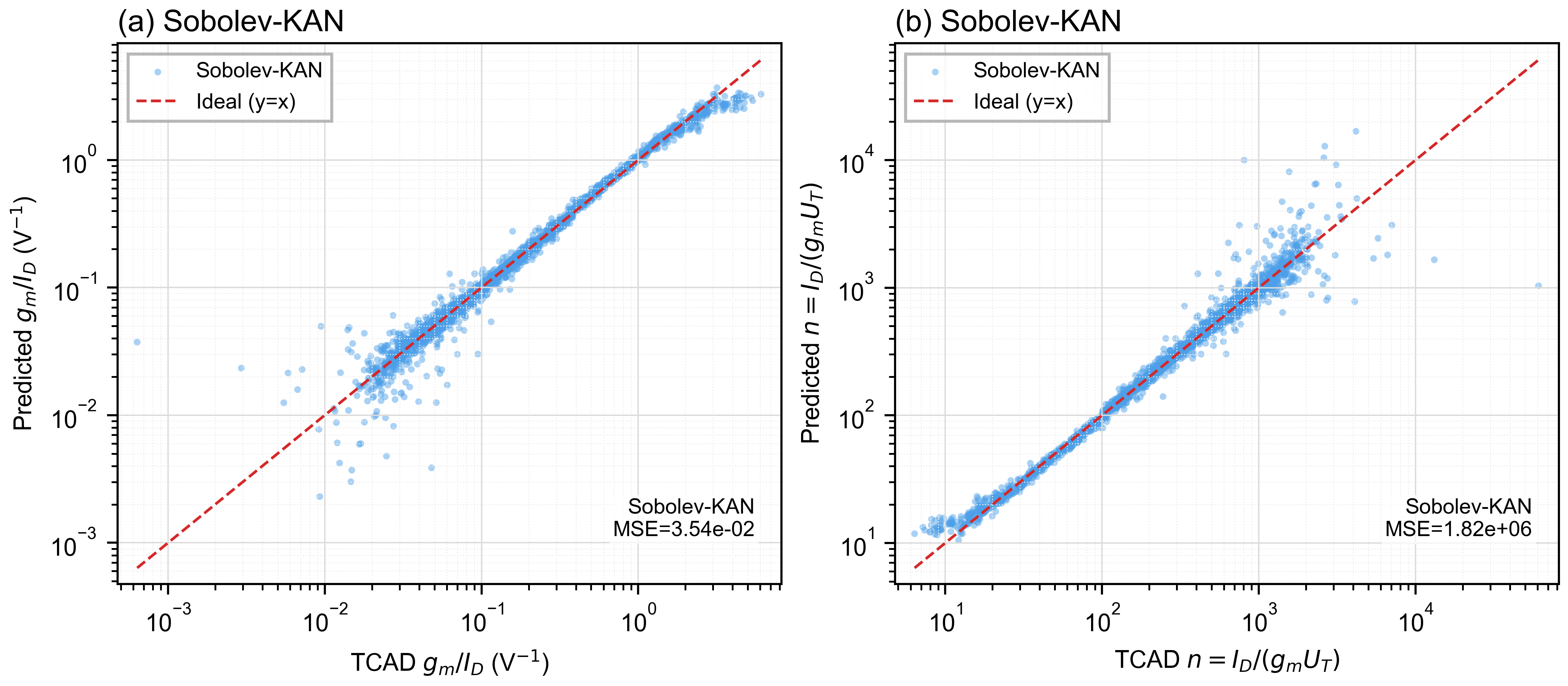}
\caption{Source-model prediction of $g_m/I_d$ and $n=I_d/(g_mU_T)$, using $U_T=25.85$ mV as the 300 K plotting convention. The comparison includes finite positive-$g_m$ points with $I_d\geq10^{-3}$ A. Here $n$ denotes the displayed current/transconductance ratio.}
\label{fig:gmid_n_validation}
\end{figure}

The source predictions also agree with TCAD for $g_m/I_d$ and $n=I_d/(g_mU_T)$ in the evaluated positive-current subset (Fig.~\ref{fig:gmid_n_validation}). We use $U_T=25.85$ mV as the 300 K plotting convention and retain finite positive-$g_m$ points with $I_d\geq10^{-3}$ A. Here $n$ is the displayed algebraic ratio. Both quantities use current magnitude and slope from the same source function.

\FloatBarrier
\section{Symbolic distillation of IdVg, IdVd and threshold voltage}
\subsection{An inspectable source enables complete elementary task representations}
\begin{figure}[htbp]
\centering
\includegraphics[width=\textwidth,height=0.37\textheight,keepaspectratio]{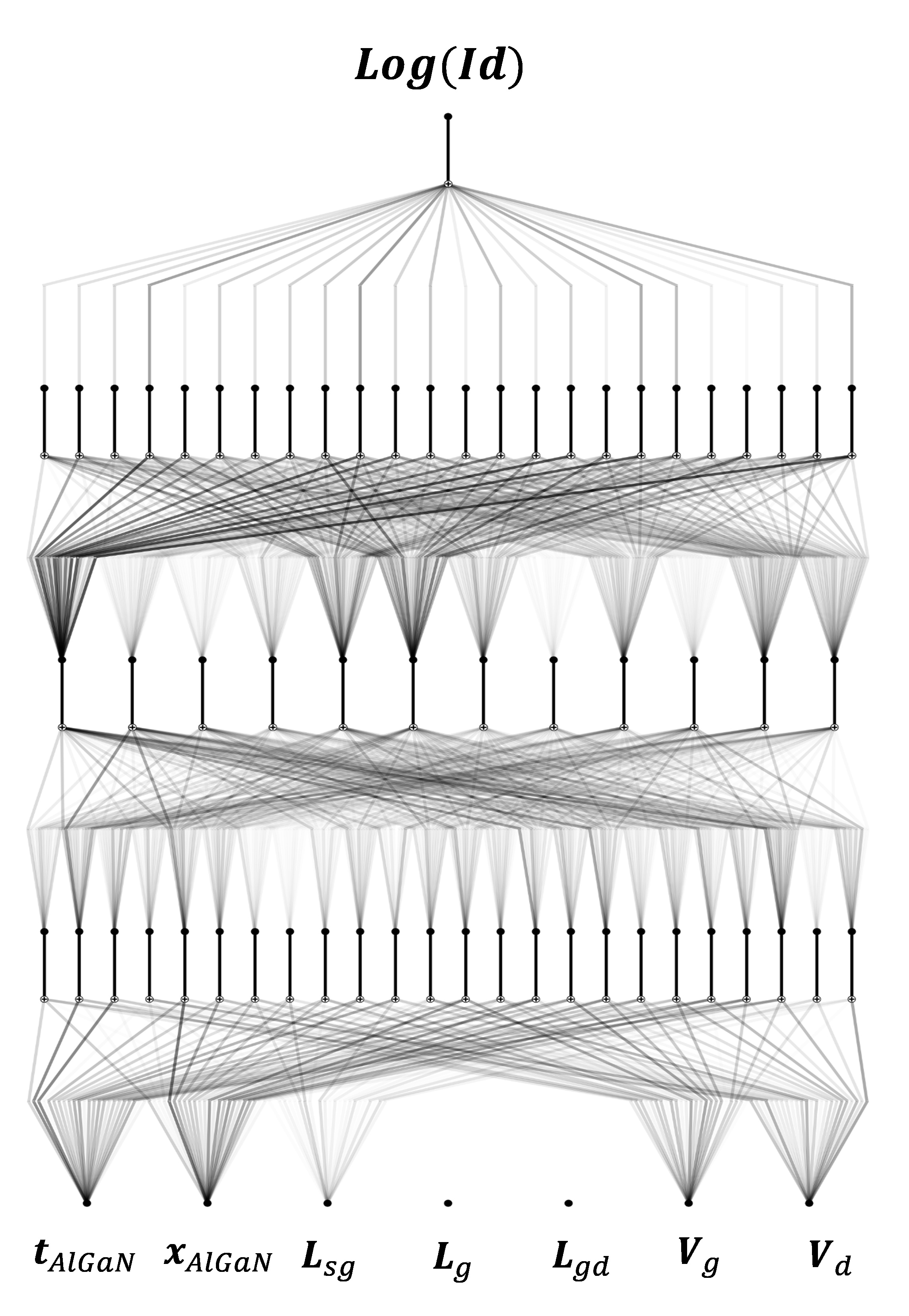}
\caption{Inspectable joint-source graph after pruning. Retained paths expose the geometry/bias dependence of the hybrid elementary--B-spline representation within the source task window. Complete compositions are given in Supplementary Section S8; both compact task formulas preserve a path from every physical input.}
\label{fig:kan_graph_after_appendix}
\end{figure}

The joint source is a hybrid composition of 116 elementary edges and 639 numerical B-spline edges, including 24 spline edges in the output layer (Table~\ref{tab:symbolization_stats}). The explicit edge structure allows the coupled mapping to be inspected while retaining the flexibility of spline approximation. The pruned graph has stronger paths for barrier and source-access descriptors within the design window (Fig.~\ref{fig:kan_graph_after_appendix}). Supplementary Section S8 provides the full recursive and nested expressions.

\begin{table}[htpb]
\centering
\caption{Joint-source hybrid representation: retained elementary and numerical spline edges.}
\label{tab:symbolization_stats}
\scriptsize
\setlength{\tabcolsep}{3pt}
\begin{tabular}{lccc}
\hline
Layer & symbolic edges & B-spline edges & retained edges \\
\hline
Layer 0 & 46 & 114 & 160 \\
Layer 1 & 43 & 245 & 288 \\
Layer 2 & 27 & 256 & 283 \\
Layer 3 & 0  & 24  & 24  \\
\hline
Total & 116 & 639 & 755 \\
\hline
\end{tabular}
\end{table}

In the compact task-specific KANs, every surviving edge is expressed by elementary functions. The joint source retains local spline flexibility, and the compact branches provide directly evaluable transfer and output formulas. Each formula preserves a path from all five geometry/material inputs and both voltages. Its full geometry-conditioned current dependence can therefore be examined within the assigned task.

\FloatBarrier
\subsection{Spline-free formulas retain the complete-slice current criterion}
\begin{figure}[htbp]
\centering
\includegraphics[width=\textwidth,height=0.39\textheight,keepaspectratio]{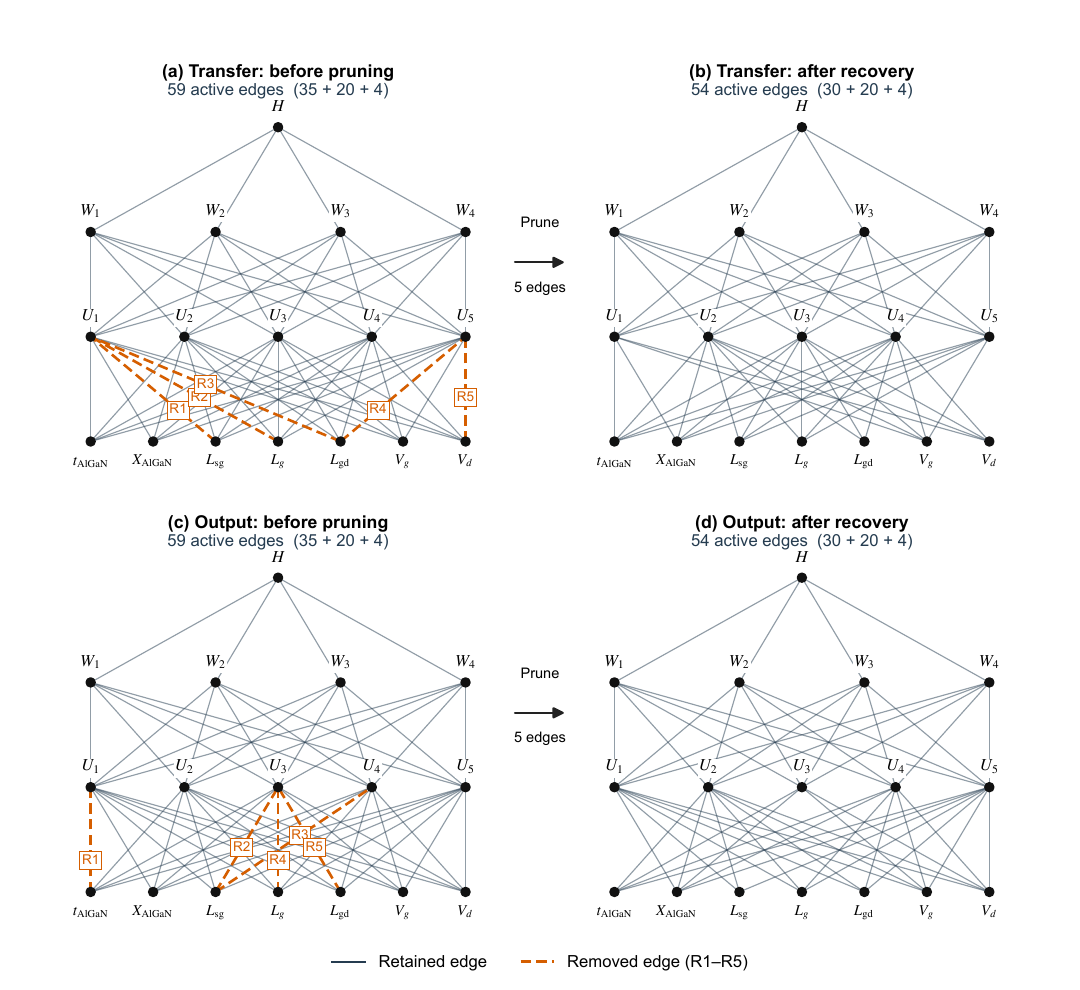}
\caption{Checkpoint-derived before/after masks of the transfer and output compact teachers. Node identities are fixed; solid branches are retained and orange dashed R1--R5 branches are removed. Each teacher changes from 59 to 54 edges while retaining every input and all nine hidden nodes. Removed branches are tabulated in Supplementary Table S2.}
\label{fig:pruning}
\end{figure}

Each task-specific teacher has 59 active connections before masking and 54 after recovery; all nine hidden nodes remain. Figure~\ref{fig:pruning} identifies the five removed first-layer branches for each task with node identities fixed. Elementary replacement yields 238 free coefficients in the transfer formula and 255 in the output formula, with 47 fixed normalization constants in each. The recorded factorized counts are 577 and 632 scalar expression operations. The resulting evaluators contain no numerical splines, and their coefficients, derivatives and input dependence are directly accessible.

Both frozen formulas satisfy the 2\% current criterion on validation and reserved-test devices, overall and on every complete observed bias slice (Table~\ref{tab:accuracy}). Transfer test NRMSE is 1.47\%, with 1.20\% at $V_d=1$ V and 1.70\% at $V_d=10$ V. Output test NRMSE is 1.61\% overall and at most 1.74\% across the five gate-bias slices. Every recorded device-bootstrap upper bound is also below 2\% (Supplementary Table S1). Complete elementary replacement thus preserves the specified current accuracy across the evaluated geometry-conditioned tasks.

\begin{table}[t]
\centering
\caption{Frozen full-precision symbolic-model accuracy. All entries are percentages of fixed training target RMS. ``Worst slice'' is the largest aggregate current NRMSE over two transfer or five output slices. Derivative columns refer to the same task current function.}
\label{tab:accuracy}
\small
\begin{tabular}{llrrrrr}
\toprule
Task & Partition & $I_d$ & Worst slice & $g_m$ & $\partial g_m/\partial V_g$ & $g_{\rm ds}$\\
\midrule
Transfer & Validation & 1.57 & 1.82 & 5.83 & 35.82 & --\\
Transfer & Test & 1.47 & 1.70 & 5.57 & 34.07 & --\\
Output & Validation & 1.63 & 1.83 & -- & -- & 7.35\\
Output & Test & 1.61 & 1.74 & -- & -- & 7.06\\
\bottomrule
\end{tabular}
\end{table}

Validation current NRMSEs change from 1.35\%/1.60\% in the recovered numerical teachers to 1.57\%/1.63\% in the elementary formulas. These refinement endpoints quantify the current-error cost of obtaining a fully elementary evaluator, with both representations meeting the same acceptance criterion. Coefficient refinement uses current and derivative labels, preserving internal derivative consistency through conversion. Test derivative NRMSEs are 5.57\% for $g_m$, 34.07\% for transfer curvature and 7.06\% for $g_{\rm ds}$ (Table~\ref{tab:accuracy}). They measure derivative-target agreement separately from the aggregate current criterion.

Factoring $\eta=0.01$ before printing coefficients to two decimal places preserves the separately checked current criterion. Supplementary Sections S5--S6 provide the coefficient tables and full-precision evaluators; Section S3 reports rounding checks and realized loss-component shares. These records specify how to evaluate the compact recurrence, including normalization and physical-voltage chain-rule factors.

\FloatBarrier
\subsection{Symbolic formulas distinguish barrier and access-region electrical trends}
\begin{figure}[htbp]
\centering
\includegraphics[width=\textwidth,height=0.29\textheight,keepaspectratio]{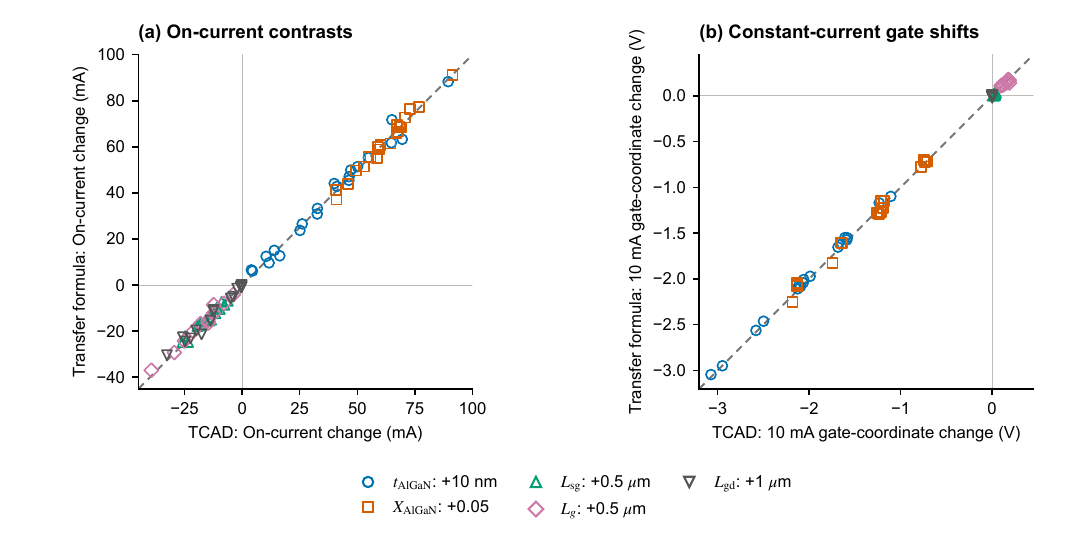}
\caption{Matched validation-device geometry contrasts in TCAD and the frozen transfer formula. Matched pairs hold the other four descriptors fixed. Panel (a) compares on-current changes at $V_g=1$ V, $V_d=10$ V; panel (b) compares the 10 mA gate-coordinate shifts on the observed grid, with crossing-valid pairs only. Diagonals indicate agreement, not a fitted regression. All parameter families and exclusions remain in Supplementary Section S4.}
\label{fig:physics}
\end{figure}

To examine geometry-dependent electrical trends, we compare matched validation-device pairs that differ by one adjacent parameter level while the other four descriptors remain fixed (Fig.~\ref{fig:physics}). On-current is evaluated at $V_g=1$ V and $V_d=10$ V. The gate coordinate $V_c$ is the first rising 10 mA crossing, interpolated on the same observed 0.5 V grid for TCAD and formula predictions. The comparisons assess changes in current amplitude and turn-on position, including cases where both change.

A 10 nm increase in barrier thickness raises on-current in all 21 matched TCAD pairs. Median changes are 40.00 mA in TCAD and 42.85 mA in the transfer formula. Increasing Al fraction by 0.05 also raises current in all 21 pairs, with medians of 60.09 and 60.72 mA. Both changes shift the 10 mA gate coordinate negatively. Over 17 crossing-valid thickness pairs, medians are $-2.059$ V in TCAD and $-2.007$ V in the transfer formula; over 19 composition pairs, they are $-1.262$ and $-1.292$ V. The independently fitted output formula reproduces the positive current contrasts, with medians of 37.58 and 59.74 mA. The barrier changes therefore combine increased on-current with an earlier constant-current crossing in these pairs.

Increasing $L_{\mathrm{gd}}$ by 1 $\mu$m gives median on-current changes of $-8.63$ mA in TCAD and $-8.32$ mA in transfer over 18 pairs. The median gate-coordinate changes are $+0.871$ and $+0.025$ mV over 17 crossing-valid pairs; their sign and magnitude are unresolved at the 0.5 V acquisition spacing. Thus drain-access length has a resolved current-amplitude effect here, whereas the barrier changes affect both current and turn-on position. Supplementary Section S4 includes all geometry families, the $L_{\mathrm{sg}}$ and $L_g$ current contrasts, crossing exclusions and shared-device counts.

The symbolic function gives an exact sensitivity relation for a simple continuous crossing:
\begin{equation}
\begin{aligned}
F_m'(H)&=s_m\cosh[20\tanh(H/20)]\operatorname{sech}^2(H/20)>0,\\
\frac{\partial V_c}{\partial p_a}&=-\frac{H_{T,p_a}}{H_{T,V_g}}.
\end{aligned}
\label{eq:isocurrent}
\end{equation}
The common readout derivative cancels, so crossing sensitivity depends on the ratio of the full latent geometry and gate sensitivities. Together with Eq.~\eqref{eq:chain}, this relation allows amplitude, slope, curvature and crossing changes to be examined from the complete formula. Figure~\ref{fig:physics} compares finite-grid contrasts, while the identity describes the continuous function; their evaluation definitions remain distinct.

\subsection{A six-input formula resolves constant-current threshold voltage}

Threshold distillation maps device descriptors and drain bias directly to the gate voltage solving $I_d=+1\,\mu$A. Labels are extracted from the original signed-current transfer sweeps with PCHIP; $V_g=V_{\rm th}$ is the solved output, leaving six independent inputs. A specified current criterion defines an operational threshold\cite{ortizconde2002threshold}, distinct from the source-model $g_m$-tangent FoM and the 10 mA coordinate above. On the 200 reserved-test devices, 328 of 400 transfer curves have extractable thresholds; the remaining 72 are left-censored at the acquisition window and are excluded from exact-threshold error evaluation.

With $\mathbf q=\operatorname{Normalization}(\mathbf x;\mathbf a,\mathbf b)$ and $\mathbf x=(t_{\rm AlGaN},X_{\rm AlGaN},L_{\rm sg},L_g,L_{\rm gd},V_d)$, the affine-folded formula is

\begin{equation}
\begin{aligned}
U_j&=b_j^{(1)}+\sum_{i=1}^{6}E_{ji}^{(1)}(q_i),&&j=1,\ldots,4,\\
W_k&=b_k^{(2)}+\sum_{j=1}^{4}E_{kj}^{(2)}(U_j),&&k=1,2,\\
V_{\rm th}&=-4.93882998+G_1(W_1)+G_2(W_2),\\
E(u)&=\sum_{r=1}^{d}a_ru^r+cS(Au+B),&&S(z)=\frac{z}{1+e^{-z}}.
\end{aligned}
\label{eq:vth}
\end{equation}
\begin{equation}
\begin{aligned}
G_1(w)={}&1.37793981w-1.34848604w^2+1.05442182w^3\\
&+0.23935254S(-8.07676125w-2.11712503),\\
G_2(w)={}&-3.05191118w+0.03201466w^2\\
&+0.76079577w^3-0.25581857w^4.
\end{aligned}
\label{eq:vth_readout}
\end{equation}

\begin{figure}[htbp]\centering
\includegraphics[width=\textwidth,height=0.40\textheight,keepaspectratio]{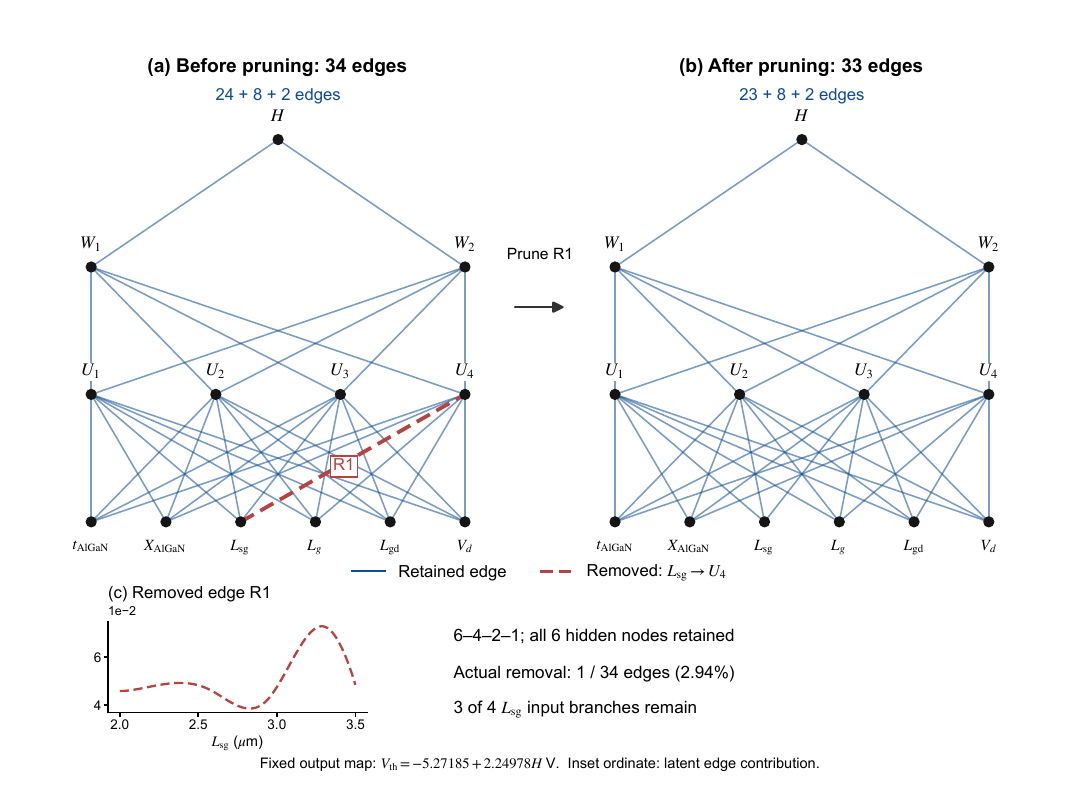}
\caption{Checkpoint-derived threshold-network pruning with fixed node identities. The graph changes from 34 to 33 edges by deleting $L_{\rm sg}\rightarrow U_4$ (2.94\%), while preserving all inputs and hidden nodes. The inset shows the removed latent edge; the checkpoint's fixed affine voltage readout is absorbed into Eqs.~\eqref{eq:vth}--\eqref{eq:vth_readout}. Complete edge-function trees are preserved in Supplementary Fig. S1.}\label{fig:vth_pruning}
\end{figure}

The $6$--$4$--$2$--$1$ network retains 33 of 34 edges and all six hidden nodes (Fig.~\ref{fig:vth_pruning}). Removing $L_{\rm sg}\rightarrow U_4$ leaves three other source-access paths. Its 99 fitted coefficients contain two SiLU terms and no residual splines. The frozen formula achieves test RMSE 21.67 mV, MAE 15.46 mV and a 95th-percentile absolute error of 43.81 mV. RMSEs at $V_d=1$ and 10 V are 17.06 and 25.60 mV, respectively. Supplementary Section S9 gives all edges, biases, exact normalization, the full function-tree figure and a NumPy evaluator. The equivalent affine rewrite agrees with the frozen evaluator to $1.12\times10^{-13}$ V on validation inputs.

\subsection{Thickness--composition coupling connects threshold and current trends}

Matched validation pairs at $V_d=10$ V show the same barrier-induced negative shifts in the raw PCHIP labels and threshold formula. Increasing thickness by 10 nm gives median shifts of $-2.137$ and $-2.124$ V over 15 pairs; increasing Al fraction by 0.05 gives $-1.257$ and $-1.264$ V over 18 pairs. The negative directions agree in every thickness and composition pair. These low-current shifts complement the barrier-related on-current increases and 10 mA crossing shifts from the current formulas.

The strongest structural result is nonadditive thickness--composition coupling. An auxiliary model with arbitrary univariate main effects on each sampled input level has validation RMSE 446.0 mV. Adding one $t_{\rm nm}X$ term reduces this to 82.8 mV, with coefficient $-0.8781$ V/(nm$\cdot$unit mole fraction). Both diagnostics are fitted to training labels and evaluated on validation curves, independently of the frozen 99-coefficient KAN. Their comparison isolates a thickness--composition interaction that separate main effects do not capture.

This interaction follows the structure expected from polarization electrostatics\cite{bernardini1997polarization,zhou2020polarization}. In the ideal one-dimensional conventional-HEMT limit of the electrostatic model, removing the additional ferroelectric term gives

\begin{equation}
V_{\rm th}^{\rm HEMT}\simeq\phi_B-\frac{\Delta E_C}{q}-\frac{\sigma_{\rm pol}(X)}{C_b},\qquad
C_b=\frac{\varepsilon_b(X)}{t}.
\label{eq:polarization}
\end{equation}

The resulting barrier contribution, $-t\sigma_{\rm pol}(X)/\varepsilon_b(X)$, couples thickness and composition. It shares the potential-balance and charge-over-capacitance structure of the MOS threshold expression\cite{hu_mos_threshold}, with polarization charge supplying the HEMT term. Equation~\eqref{eq:polarization} is a structural reference; the fitted cross coefficient combines polarization, dielectric and band contributions rather than identifying each separately. The reference model uses linear-extrapolation threshold extraction. The present quantitative errors concern the specified $+1\,\mu$A PCHIP threshold; Supplementary Section S9 contains the matched-pair and drain-shift diagnostics.

\section{Discussion}
Robust Sobolev supervision gives the joint GaN current source slope and curvature information, which contributes to its FoM and screening-rank results. Task-specific KANs then provide fully elementary representations that satisfy the complete-slice current criterion. The framework applies established KAN and transistor symbolic-regression methods\cite{liu2024kan,liu2024kan2,novkin2026kolmogorov} to the coupled GaN structure--bias problem, using a flexible source for joint electrical approximation and smaller task formulas for explicit analysis.

The symbolic representations expose complementary electrical quantities. The IdVg and IdVd formulas retain geometry--bias current dependence and analytic derivatives; the six-input threshold formula directly resolves the fixed-current gate coordinate. Their shared Normalization $(x-a)/b$ notation makes the input transforms explicit while retaining each model's numerical scales. Together, the three tasks connect current amplitude, electrical sensitivities and barrier-controlled threshold shifts within one inspectable modeling framework.

The matched contrasts help distinguish electrical effects relevant to geometry selection. Barrier thickness and composition change on-current and the constant-current gate position, consistent with 2DEG charge models\cite{asgari2006control,sharbati2021analytical} and nitride polarization physics\cite{bernardini1997polarization}. Drain-access length primarily changes the resolved current amplitude in these pairs, consistent with access-resistance contributions in physical GaN compact models\cite{khandelwal2012physics}. Charge, potential and resistance observations would distinguish the contributions of electrostatics, mobility and field redistribution. The finite contrasts establish the electrical pattern in the matched sampled geometries.

The evaluation scope follows the electrical tasks. The 2\% criterion concerns aggregate signed current on complete observed slices; derivatives retain their independently reported errors, and individual-device current slices can reach 5.68\% and 8.49\%. At 2,000 shared validation bias points, the two accepted formulas differ by RMSE 2.237 mA, so they are used as separate transfer and output representations. Low-current sign, zero-bias conductance and high-drain derivative diagnostics are fully reported in Supplementary Section S4. Source-stage baseline comparisons use their recorded labels and sampling, with the split-annotation discrepancy and schematic literature FoM references specified in Supplementary Section S8 and the relevant captions. These definitions preserve a clear application scope: device screening and task-specific symbolic analysis in the evaluated design window.

Shared-intersection constraints and new off-slice TCAD data would allow the two elementary task functions to be assessed as a joint current surface. Circuit evaluation would require charge/capacitance consistency and simulator-convergence testing. Neural self-heating and NQS models\cite{tung2024novel,tung2024non} offer approaches to dynamic extensions. The source function, elementary task expressions and electrical acceptance records provide components for this work.

\section{Conclusion}
The geometry-conditioned GaN HEMT framework connects robust derivative-aware prediction with explicit symbolic models. Sobolev-KAN source evaluation preserves device-screening information, including 95\% maximum-transconductance top-decile overlap. IdVg and IdVd distillation yields two spline-free 54-edge formulas with reserved-test current NRMSEs of 1.47\% and 1.61\%, satisfying the 2\% criterion on every complete observed bias slice. The six-input, 33-edge threshold formula achieves 21.67 mV RMSE on 328 extractable test curves at $+1\,\mu$A. Matched contrasts reproduce barrier-driven current and threshold changes, and the diagnostic comparison identifies thickness--composition coupling consistent with polarization electrostatics. The combined representations support device selection and direct analysis of geometry-dependent electrical behavior for DTCO.

\section*{Data and code availability}
The accompanying source-data package includes full-precision transfer/output evaluators, coefficient tables, split and acceptance manifests, physical-analysis scripts and matched-pair data. SHA-256 records link the figure assets to their original files. The full ATLAS-exported dataset remains in the project. The historical source repository is \url{https://github.com/PickleFermi/GaNHEMT_KAN}; accessibility of particular expansion files and a public archival release have not been newly verified. Supplementary Information records the source expression and both compact coefficient sets. The Vth bundle adds the frozen formula, original PCHIP test metrics, exact affine rewrite, all edge coefficients and checkpoint-derived function trees.

\section*{AI-assisted editing}
AI assistance was used to merge and edit the supplied manuscripts and to check figure/reference retention; no new simulation data or numerical model results were generated for this merge.

\FloatBarrier

\clearpage
\newgeometry{left=13.5mm,right=13.5mm,top=16.51mm,bottom=16.51mm}
\setlength{\LTcapwidth}{\textwidth}
\setlength{\tabcolsep}{4pt}
\setcounter{section}{0}
\setcounter{subsection}{0}
\setcounter{equation}{0}
\setcounter{table}{0}
\setcounter{figure}{0}
\renewcommand{\thesection}{S\arabic{section}}
\renewcommand{\thesubsection}{\thesection.\arabic{subsection}}
\renewcommand{\theequation}{S\arabic{equation}}
\renewcommand{\thetable}{S\arabic{table}}
\renewcommand{\thefigure}{S\arabic{figure}}
\renewcommand{\theHsection}{S\arabic{section}}
\renewcommand{\theHsubsection}{S\arabic{section}.\arabic{subsection}}
\renewcommand{\theHequation}{S\arabic{equation}}
\renewcommand{\theHtable}{S\arabic{table}}
\renewcommand{\theHfigure}{S\arabic{figure}}
\section*{Supplementary Information}

\section{Data contract, coordinates and complete-slice acceptance}
Raw input order is $(t_{\rm AlGaN},X_{\rm AlGaN},L_{\rm sg},L_g,L_{\rm gd},V_g,V_d)$. Raw lengths are in $\mu$m; the first component $0.025$ corresponds to $25.00$ nm. Currents are the signed ATLAS drain-terminal exports in A under the original width convention, without additional per-width normalization. Electrical-ID equals parameter-ID plus one. The disjoint partitions contain 1,597/200/200 training/validation/test devices. Transfer counts are 70,268/8,800/8,800 and output counts are 247,535/31,000/31,000. All sweeps of a device remain in its partition.

The sampled levels are $t=15,25,35,45$ nm, $X=0.15,0.20,0.25,0.30,0.35$, $L_{\rm sg}=2,2.5,3,3.5\,\mu$m, $L_g=1,1.5,2,2.5,3\,\mu$m and $L_{\rm gd}=2,3,4,5,6\,\mu$m. Transfer slices use $V_d=1,10$ V and $V_g=-9.5:0.5:1$ V; output slices use $V_g=-3,-2,-1,0,1$ V and $V_d=0:0.5:15$ V. No continuous interpolation or off-slice acceptance follows from these bounds.

Nominal absorbed coordinates used to describe the paper formula are
\begin{equation}
\begin{aligned}
q_1&=(1000t-30.00)/15.00,&q_2&=(X-0.25)/0.10,\\
q_3&=(L_{\rm sg}-2.75)/0.75,&q_4&=(L_g-2.00)/1.00,\\
q_5&=(L_{\rm gd}-4.00)/2.00,\\
q_6^{(T)}&=(V_g+4.25)/5.25,&q_7^{(T)}&=(V_d-5.50)/4.50,\\
q_6^{(O)}&=(V_g+1.00)/2.00,&q_7^{(O)}&=(V_d-7.50)/7.50.
\end{aligned}
\end{equation}
These maps combine the numerical teacher's approximately $[-0.9,0.9]$ normalization with its first symbolic-layer coordinate transform. Small floating-point departures from the nominal centers/radii are retained in each \texttt{paper\_format/exact\_paper\_formula.json}; the original full-precision evaluator is authoritative for the frozen metrics. The absorbed-coordinate evaluator and the rounded printing approximation have separate audits.

Fixed training RMS values, approximately displayed, are $(8.27\times10^{-2}\,\mathrm A,1.65\times10^{-2}\,\mathrm{A/V},4.38\times10^{-3}\,\mathrm{A/V^2})$ for transfer current, $g_m$ and $\partial g_m/\partial V_g$, and $(1.36\times10^{-1}\,\mathrm A,1.54\times10^{-2}\,\mathrm{A/V})$ for output current and $g_{\rm ds}$. Full-precision normalizers reside in the freeze/evaluation records. Every slice uses its task-wide normalizer, without recomputing a slice RMS. Device weights give each device equal total weight.

Table~\ref{tab:acceptance} reports the frozen formulas, not the printing approximations. Upper95 values are the recorded 1,000-resample device-bootstrap upper bounds, conditional on the fitted formula, not optimizer-seed uncertainty. The 2\% gate applies only to overall and complete-slice current NRMSE. No derivative or worst-device 2\% bound is claimed.
\begingroup\footnotesize
\begin{longtable}{lllrrrrr}
\caption{Complete-slice frozen full-precision NRMSE and current bootstrap upper bounds, in percent.}\label{tab:acceptance}\\
\toprule Task & Split & Slice & $I_d$ & $g_m$ & $\partial g_m/\partial V_g$ & $g_{\rm ds}$ & $I_d$ upper95\\\midrule
\endfirsthead
\toprule Task & Split & Slice & $I_d$ & $g_m$ & $\partial g_m/\partial V_g$ & $g_{\rm ds}$ & $I_d$ upper95\\\midrule\endhead
\midrule\multicolumn{8}{r}{Continued on next page}\\\endfoot
\bottomrule\endlastfoot
Transfer & Val. & Overall & 1.5655 & 5.8271 & 35.8224 & -- & 1.6786 \\
Transfer & Val. & $V_{d}=1$ V & 1.2665 & 4.7331 & 29.2044 & -- & 1.3315 \\
Transfer & Val. & $V_{d}=10$ V & 1.8159 & 6.7460 & 41.3955 & -- & 1.9758 \\
Transfer & Test & Overall & 1.4680 & 5.5685 & 34.0661 & -- & 1.5558 \\
Transfer & Test & $V_{d}=1$ V & 1.1955 & 4.4691 & 28.3935 & -- & 1.2609 \\
Transfer & Test & $V_{d}=10$ V & 1.6974 & 6.4841 & 38.9205 & -- & 1.8151 \\
Output & Val. & Overall & 1.6310 & -- & -- & 7.3519 & 1.7386 \\
Output & Val. & $V_{g}=-3$ V & 1.7926 & -- & -- & 5.6703 & 1.9593 \\
Output & Val. & $V_{g}=-2$ V & 1.4833 & -- & -- & 5.5986 & 1.6111 \\
Output & Val. & $V_{g}=-1$ V & 1.4693 & -- & -- & 5.4803 & 1.5904 \\
Output & Val. & $V_{g}=0$ V & 1.5444 & -- & -- & 6.7150 & 1.6900 \\
Output & Val. & $V_{g}=1$ V & 1.8283 & -- & -- & 11.4731 & 1.9775 \\
Output & Test & Overall & 1.6072 & -- & -- & 7.0556 & 1.7364 \\
Output & Test & $V_{g}=-3$ V & 1.7167 & -- & -- & 5.6953 & 1.8618 \\
Output & Test & $V_{g}=-2$ V & 1.4251 & -- & -- & 5.6467 & 1.5816 \\
Output & Test & $V_{g}=-1$ V & 1.4681 & -- & -- & 5.8326 & 1.6313 \\
Output & Test & $V_{g}=0$ V & 1.6601 & -- & -- & 6.6407 & 1.8671 \\
Output & Test & $V_{g}=1$ V & 1.7397 & -- & -- & 10.3182 & 1.8928 \\
\end{longtable}
\endgroup
\section{Actual pruning masks and training stages}
Each selected 7--5--4--1 teacher has 59 active edges before masking (35/20/4 by layer) and 54 afterwards (30/20/4). All nine hidden nodes and paths from all seven inputs remain. Table~\ref{tab:pruning} lists cumulative removals; source and destination indices here are one-based. R identifiers match the main figure. A removed branch does not make its source parameter irrelevant.
\begin{longtable}{llrrlr}
\caption{Removed first-layer branches. Effective RMS is in the teacher's latent coordinates, not a physical parameter sensitivity.}\label{tab:pruning}\\
\toprule Task & Edge & Input $i$ & Node $j$ & Stage & Effective RMS\\\midrule
\endfirsthead
\toprule Task & Edge & Input $i$ & Node $j$ & Stage & Effective RMS\\\midrule\endhead
\midrule\multicolumn{6}{r}{Continued on next page}\\\endfoot
\bottomrule\endlastfoot
IdVg & R1 & 3 & 1 & cut10 & 0.00104 \\
IdVg & R2 & 4 & 1 & cut10 & 0.0011 \\
IdVg & R3 & 5 & 1 & cut5 & 0.000483 \\
IdVg & R4 & 5 & 5 & cut10 & 0.00983 \\
IdVg & R5 & 7 & 5 & cut5 & 0.00575 \\
IdVd & R1 & 1 & 1 & cut5 & 0.00185 \\
IdVd & R2 & 3 & 3 & cut10 & 0.00326 \\
IdVd & R3 & 3 & 4 & cut10 & 0.00534 \\
IdVd & R4 & 4 & 3 & cut10 & 0.005 \\
IdVd & R5 & 5 & 3 & cut5 & 0.00116 \\
\end{longtable}
Numerical teachers use cubic B-splines with a SiLU base and grid size five. Effective coefficient L1 regularization uses $\lambda=10^{-4}$: selected transfer/output endpoint budgets are 1,000/1,200 updates. Edge ranking combines the global training effective-activation RMS rank and task-weighted electrical-loss mask-gradient ranks with equal rank-mixture coefficients; the calibration uses 8,192 training points. Destination affine factors enter effective coefficients. L1 sparsity candidates and protected-input masking rules are recorded in the original protocol files.

Progressive cut5/cut10 masking is followed by up to 1,000 transfer or 1,800 output recovery updates per stage, with L1 off and the original electrical objectives retained. The final 54-edge masks remove five first-layer branches each. Symbolic candidates are initialized from surviving training-domain edge functions, then jointly refined on original electrical labels. Selected expressive-library budgets are 12,000 transfer and 10,000 output updates, with 2,000 additional transfer refinement updates. There is no separate teacher-fidelity target in this refinement. Checkpoint selection is by validation; the formulas were frozen before reserved-test evaluation.

The selected transfer formula has 238 free coefficients, 47 fixed normalization constants, 577 recorded factorized scalar operations and 28 nonlinear elementary edges; output has 255, 47, 632 and 27, respectively. These bookkeeping counts do not imply one short microscopic law. No matched current-data MLP comparison or controlled isolation of the effect of L1 alone is established.

\section{Loss definitions, realized shares and printing approximation}
The main text specifies the unchanged objectives: transfer coefficients $(0.99,0.01,0.10,0.01)$ for linear current, logarithmic current, $g_m$ and $\partial g_m/\partial V_g$; output coefficients $(0.99,0.01,0.10)$ for linear current, logarithmic current and $g_{\rm ds}$. The linear term is weighted MSE/RMS$^2$, covering every valid signed observation. The log-like term uses truth mask $I_d>10^{-10}$ A and residual $[\operatorname{asinh}(\widehat I_d/I_0)-\operatorname{asinh}(I_d/I_0)]/\ln10$ with $I_0=10^{-10}$ A and Huber threshold 2. Derivative residuals are normalized by their own fixed training RMS before Huber threshold 1. No extra asinh auxiliary current loss is added. This loss is not a division into ohmic and subthreshold bias regions.

At the frozen validation formulas, the weighted linear/logarithmic contributions are 12.07/87.93\% of the transfer current-loss subtotal and 19.08/80.92\% of the output subtotal. As fractions of total electrical loss, transfer contributions are 8.740/63.691/6.116/21.453\% and output contributions are 15.978/67.780/16.242\%. Nominal coefficients therefore do not equal realized optimization shares. Exact component arrays remain in the freeze metrics.

Coefficient tables in Sections S5/S6 use $\eta=0.01$ and two decimal places after factoring. Direct rounding of the unscaled coefficients is a different operation. Table~\ref{tab:printing} reports the separately evaluated printing approximations. No parameter refitting is done for this audit. It reuses the established partitions for numerical-format verification, rather than a new independent experiment. Printed IdVg has recorded validation maximum bootstrap upper95 1.9873\%; the printed IdVd audit has no bootstrap record, so the frozen full-precision bound is not assigned to it.
\begin{longtable}{llrr}
\caption{Two-decimal scaled printing approximation current NRMSE, in percent.}\label{tab:printing}\\
\toprule Task & Split & Overall $I_d$ & Worst complete slice $I_d$\\\midrule
\endfirsthead
\toprule Task & Split & Overall $I_d$ & Worst complete slice $I_d$\\\midrule\endhead
\midrule\multicolumn{4}{r}{Continued on next page}\\\endfoot
\bottomrule\endlastfoot
Transfer & Val. & 1.5683 & 1.8237 \\
Transfer & Test & 1.4703 & 1.7042 \\
Output & Val. & 1.6712 & 1.9119 \\
Output & Test & 1.6725 & 1.8459 \\
\end{longtable}
\section{Validation-only physical exploration and its boundaries}
The physical analysis uses the 200 validation devices only, with no fitting, new simulation or test-based hypothesis selection. Matched pairs differ by one adjacent parameter level while all other descriptors agree exactly. On-current contrasts use $V_g=1$ V and $V_d=10$ V. The 10 mA gate coordinate is the first rising crossing interpolated linearly on the observed $0.5$ V grid; it is not an independently established threshold or DIBL standard. Both devices must have usable TCAD and formula crossings to enter a gate-shift contrast. The following complete parameter families are retained rather than ranked across unequal physical step sizes.
\begingroup\small
\begin{longtable}{lrrrrr}
\caption{Median on-current finite contrasts and sign agreement with TCAD.}\label{tab:physical-current}\\
\toprule Parameter increase & Pairs & TCAD (mA) & Transfer (mA) & Output (mA) & Sign T/O\\\midrule
\endfirsthead
\toprule Parameter increase & Pairs & TCAD (mA) & Transfer (mA) & Output (mA) & Sign T/O\\\midrule\endhead
\midrule\multicolumn{6}{r}{Continued on next page}\\\endfoot
\bottomrule\endlastfoot
$t$: 10 nm & 21 & 40.00 & 42.85 & 37.58 & 21/21; 21/21 \\
$X$: 0.05 & 21 & 60.09 & 60.72 & 59.74 & 21/21; 21/21 \\
$L_{\rm sg}$: 0.5 $\mu$m & 18 & -14.49 & -15.03 & -14.56 & 18/18; 18/18 \\
$L_g$: 0.5 $\mu$m & 11 & -14.85 & -16.50 & -14.99 & 11/11; 11/11 \\
$L_{\rm gd}$: 1 $\mu$m & 18 & -8.63 & -8.32 & -9.21 & 17/18; 16/18 \\
\end{longtable}
\begin{longtable}{lrrrr}
\caption{Median 10 mA gate-coordinate finite contrasts; this table preserves small magnitudes needed to show the unresolved drain-access shift.}\label{tab:physical-gate}\\
\toprule Parameter increase & Valid pairs & TCAD (V) & Transfer (V) & Pair RMSE (V)\\\midrule
\endfirsthead
\toprule Parameter increase & Valid pairs & TCAD (V) & Transfer (V) & Pair RMSE (V)\\\midrule\endhead
\midrule\multicolumn{5}{r}{Continued on next page}\\\endfoot
\bottomrule\endlastfoot
$t$: 10 nm & 17 & -2.059 & -2.007 & 0.034 \\
$X$: 0.05 & 19 & -1.262 & -1.292 & 0.054 \\
$L_{\rm sg}$: 0.5 $\mu$m & 16 & 0.030 & 0.021 & 0.011 \\
$L_g$: 0.5 $\mu$m & 10 & 0.161 & 0.143 & 0.018 \\
$L_{\rm gd}$: 1 $\mu$m & 17 & 0.000871 & 0.000025 & 0.009 \\
\end{longtable}
\endgroup
The 89 current pairs involve 39, 40, 34, 22 and 34 unique devices, respectively; pairs can share a device. No p values, independent-pair confidence intervals or unit-free importance ranking are inferred. The 79 gate pairs exclude 4/2/2/1/1 current pairs, respectively, for unavailable in-range crossings. The $L_{\rm gd}$ gate-shift signs agree only in 6/17 pairs. Its sub-mV median is much smaller than the acquisition step; zero electrostatic influence is not established.

Across 400 validation transfer sweeps, TCAD has 367 usable crossings and 33 left-censored sweeps; the formula has 370 usable and 30 left-censored sweeps. All 367 TCAD-valid sweeps have formula-valid crossings. Gate-coordinate RMSE is 0.201 V, MAE 0.153 V and the 95th-percentile absolute error 0.391 V. In 181 devices with valid crossings at both drain voltages, the $V_d=1\rightarrow10$ V gate shift is negative in both sources for all devices. Median shifts are $-0.384$ V (TCAD) and $-0.553$ V (transfer formula), with paired shift RMSE 0.218 V. Current acceptance does not establish this derived quantity's accuracy.

At 2,000 common validation bias points, the two source current labels agree to RMSE $4.95\times10^{-9}$ A (maximum $2.98\times10^{-8}$ A); the task formulas differ by RMSE 2.237 mA, MAE 1.637 mA and maximum absolute difference 14.486 mA. The individual formula-to-label RMSEs on these common points are 1.691 and 2.043 mA. The formulas are not one interchangeable current surface.

For output validation, predicted negative $g_{\rm ds}$ occurs at 1,872/31,000 points versus 19 negative PCHIP-derived labels; in $V_d=10$--15 V the counts are 665 versus 5. Among 9,746 high-drain points with TCAD current above 10 mA, the formula predicts 270 negative derivatives while all labels are positive. These differences do not demonstrate negative differential resistance. Transfer predicts negative $g_m$ at 14 of 4,621 observations with label current above 10 mA.

Test-boundary records are retained separately from the validation physical probes. The worst current device slices reach 5.68\% transfer and 8.49\% output. Transfer predicts nonnegative currents at 118/187 negative-label points; output does so at 144/382 points. Near-zero subsets use $|I_d|\leq10^{-10}$ A: transfer RMSE is 40.09 $\mu$A; output RMSE is 1.66849 mA on 1,784 points, with maximum absolute error 5.79298 mA. Output $V_d=0$ conductance NRMSE is 22.04\%. These observations limit leakage, turn-on and low-bias resistance interpretation.

\section{Transfer elementary coefficients}
The recurrence and elementary edge family are given in main-text Eqs. (5)--(6). In the following tables $j$ is the destination and $i$ the source; indices are one-based. At layer 1, inputs are the coordinates in Section S1; at layers 2 and 3, inputs are $U_i$ and $W_i$. The vector $\mathbf a=(a_1,\ldots,a_d)$ lists ascending powers and contains no constant term. The choices $0$, $\tanh$ and $S$ mean no nonlinear term, hyperbolic tangent and SiLU. Every node offset is $\eta\beta$. Only listed edges are active. Tables describe the scaled printing approximation, not the unchanged full-precision acceptance evaluator.
\begingroup\footnotesize
\subsection*{Layer 1}
\begin{longtable}{rrclrrr}
\caption{Scaled coefficients of layer 1. Every numerical entry has two decimal places; the common factor is $\eta=0.01$.}\label{tab:idvg-paper-layer1}\\
\toprule $j$ & $i$ & $f$ & $\mathbf a$ & $A$ & $B$ & $c$ \\ \midrule
\endfirsthead
\toprule $j$ & $i$ & $f$ & $\mathbf a$ & $A$ & $B$ & $c$ \\ \midrule
\endhead
\midrule \multicolumn{7}{r}{Continued on the next page}\\ \endfoot
\bottomrule \endlastfoot
1 & 1 & $0$ & $(-24.81, 7.04, -2.47)$ & 0.00 & 0.00 & 0.00 \\
1 & 2 & $0$ & $(-22.32, 3.91)$ & 0.00 & 0.00 & 0.00 \\
1 & 6 & $S$ & $(198.53, -31.83, -16.75)$ & -198.68 & 194.35 & 119.92 \\
1 & 7 & $0$ & $(-0.73)$ & 0.00 & 0.00 & 0.00 \\
2 & 1 & $0$ & $(5.84, -2.42, 2.14)$ & 0.00 & 0.00 & 0.00 \\
2 & 2 & $0$ & $(3.72, 1.34)$ & 0.00 & 0.00 & 0.00 \\
2 & 3 & $0$ & $(5.00, -0.68, -0.16)$ & 0.00 & 0.00 & 0.00 \\
2 & 4 & $0$ & $(-5.56, 3.26, -2.16)$ & 0.00 & 0.00 & 0.00 \\
2 & 5 & $0$ & $(0.63)$ & 0.00 & 0.00 & 0.00 \\
2 & 6 & $0$ & $(13.33, 9.71, 4.30, -4.24, -1.95)$ & 0.00 & 0.00 & 0.00 \\
2 & 7 & $0$ & $(24.52)$ & 0.00 & 0.00 & 0.00 \\
3 & 1 & $0$ & $(-11.62, 3.68, -2.33)$ & 0.00 & 0.00 & 0.00 \\
3 & 2 & $0$ & $(-10.03, 1.06, -0.90)$ & 0.00 & 0.00 & 0.00 \\
3 & 3 & $0$ & $(1.46, -0.26)$ & 0.00 & 0.00 & 0.00 \\
3 & 4 & $0$ & $(3.73, -1.36)$ & 0.00 & 0.00 & 0.00 \\
3 & 5 & $0$ & $(-4.84, 0.83)$ & 0.00 & 0.00 & 0.00 \\
3 & 6 & $0$ & $(-19.24, -8.88, 0.75, -1.19, 2.44)$ & 0.00 & 0.00 & 0.00 \\
3 & 7 & $0$ & $(-49.00)$ & 0.00 & 0.00 & 0.00 \\
4 & 1 & $0$ & $(-4.64, 6.78, -5.15)$ & 0.00 & 0.00 & 0.00 \\
4 & 2 & $0$ & $(-34.39, 10.03, -3.66)$ & 0.00 & 0.00 & 0.00 \\
4 & 3 & $0$ & $(9.64, -0.98)$ & 0.00 & 0.00 & 0.00 \\
4 & 4 & $0$ & $(11.15, -1.00)$ & 0.00 & 0.00 & 0.00 \\
4 & 5 & $0$ & $(9.11, -0.99)$ & 0.00 & 0.00 & 0.00 \\
4 & 6 & $\tanh$ & $(-16.15, 9.49, -8.98)$ & 222.10 & 410.63 & 390.72 \\
4 & 7 & $0$ & $(-7.60)$ & 0.00 & 0.00 & 0.00 \\
5 & 1 & $0$ & $(-28.05, 17.95, -8.20)$ & 0.00 & 0.00 & 0.00 \\
5 & 2 & $0$ & $(-21.43, 7.32, -4.41, 2.95)$ & 0.00 & 0.00 & 0.00 \\
5 & 3 & $0$ & $(-0.87, 0.33)$ & 0.00 & 0.00 & 0.00 \\
5 & 4 & $0$ & $(1.28, -0.71, 0.18)$ & 0.00 & 0.00 & 0.00 \\
5 & 6 & $S$ & $(32.87, -17.23, 5.92)$ & -670.09 & -232.06 & 2.18 \\
\end{longtable}
\[ \boldsymbol\beta^{(1)}=(-215.35, -4.70, 1.71, -393.24, -28.02)^\mathsf{T}.\]
Only the listed edges are present; all omitted edges are identically zero.

\subsection*{Layer 2}
\begin{longtable}{rrclrrr}
\caption{Scaled coefficients of layer 2. Every numerical entry has two decimal places; the common factor is $\eta=0.01$.}\label{tab:idvg-paper-layer2}\\
\toprule $j$ & $i$ & $f$ & $\mathbf a$ & $A$ & $B$ & $c$ \\ \midrule
\endfirsthead
\toprule $j$ & $i$ & $f$ & $\mathbf a$ & $A$ & $B$ & $c$ \\ \midrule
\endhead
\midrule \multicolumn{7}{r}{Continued on the next page}\\ \endfoot
\bottomrule \endlastfoot
1 & 1 & $\tanh$ & $(157.88, 191.09, 93.48)$ & 223.64 & -97.64 & -337.40 \\
1 & 2 & $S$ & $(88.52, -128.81, 13.83)$ & -401.41 & -1.02 & 34.68 \\
1 & 3 & $S$ & $(-114.50, -54.92, -29.43)$ & 777.02 & 413.97 & 19.05 \\
1 & 4 & $0$ & $(-0.79, -0.69, 3.08, -3.38, -6.02)$ & 0.00 & 0.00 & 0.00 \\
1 & 5 & $S$ & $(-9.30, 38.48, 17.02)$ & -765.34 & -219.48 & -1.51 \\
2 & 1 & $\tanh$ & $(-87.90, -101.25, -28.49)$ & 391.28 & -103.48 & 155.11 \\
2 & 2 & $S$ & $(-61.51, -44.80, 72.17)$ & -195.87 & -200.89 & 292.89 \\
2 & 3 & $\tanh$ & $(48.25, -7.03, -45.60)$ & 449.04 & 2.53 & -20.63 \\
2 & 4 & $S$ & $(15.97, -9.42, -12.36)$ & -394.42 & 4.50 & 5.05 \\
2 & 5 & $\tanh$ & $(-316.27, -39.71, 54.25)$ & 100.96 & -2.14 & 324.32 \\
3 & 1 & $\tanh$ & $(-88.77, -131.39, -64.59)$ & 193.93 & -97.20 & 208.88 \\
3 & 2 & $\tanh$ & $(-984.37, 41.57, 213.92)$ & 98.18 & -0.76 & 986.79 \\
3 & 3 & $S$ & $(77.32, 54.55, 9.13)$ & 825.28 & 196.50 & -16.76 \\
3 & 4 & $S$ & $(31.95, -1.09, 5.84)$ & 406.23 & -215.96 & -11.01 \\
3 & 5 & $S$ & $(342.57, -52.01, -24.72)$ & -200.12 & 205.75 & 159.21 \\
4 & 1 & $\tanh$ & $(37.59, 108.68, 71.28)$ & 383.86 & -391.76 & -299.73 \\
4 & 2 & $S$ & $(91.83, 53.45, -3.52)$ & 799.17 & 102.32 & -17.89 \\
4 & 3 & $\tanh$ & $(-8.23, -25.84, -31.71)$ & 411.89 & 106.95 & 31.46 \\
4 & 4 & $\tanh$ & $(5.62, 9.58, 10.57)$ & 200.27 & -400.17 & -137.93 \\
4 & 5 & $S$ & $(-0.25, 5.73, -7.45)$ & 793.54 & -404.52 & -3.35 \\
\end{longtable}
\[ \boldsymbol\beta^{(2)}=(-275.25, 141.39, -130.31, -472.63)^\mathsf{T}.\]
Only the listed edges are present; all omitted edges are identically zero.

\subsection*{Layer 3}
\begin{longtable}{rrclrrr}
\caption{Scaled coefficients of layer 3. Every numerical entry has two decimal places; the common factor is $\eta=0.01$.}\label{tab:idvg-paper-layer3}\\
\toprule $j$ & $i$ & $f$ & $\mathbf a$ & $A$ & $B$ & $c$ \\ \midrule
\endfirsthead
\toprule $j$ & $i$ & $f$ & $\mathbf a$ & $A$ & $B$ & $c$ \\ \midrule
\endhead
\midrule \multicolumn{7}{r}{Continued on the next page}\\ \endfoot
\bottomrule \endlastfoot
1 & 1 & $S$ & $(1178.31, -428.06, -229.69)$ & -803.40 & 102.70 & 170.16 \\
1 & 2 & $\tanh$ & $(478.42, -189.66, -309.44)$ & 811.11 & 402.05 & -306.88 \\
1 & 3 & $\tanh$ & $(-393.15, 186.06, 97.63)$ & 864.32 & 1.98 & 75.00 \\
1 & 4 & $\tanh$ & $(-16.88, 441.65, -362.29)$ & 200.56 & 399.18 & 15018.52 \\
\end{longtable}
\[ \boldsymbol\beta^{(3)}=(-14887.28)^\mathsf{T}.\]
Only the listed edges are present; all omitted edges are identically zero.\endgroup
\section{Output elementary coefficients}
Notation, source/destination indexing, $\eta=0.01$ and edge definitions are identical to Section S5, with output-specific voltage coordinates and $s_O=10.00$ mA. No residual spline branch is retained.
\begingroup\footnotesize
\subsection*{Layer 1}
\begin{longtable}{rrclrrr}
\caption{Scaled coefficients of layer 1 of the Id--Vd model. All entries use $\eta=0.01$.}\label{tab:idvd-layer1}\\
\toprule $j$ & $i$ & $f$ & $\mathbf a$ & $A$ & $B$ & $c$ \\ \midrule
\endfirsthead
\toprule $j$ & $i$ & $f$ & $\mathbf a$ & $A$ & $B$ & $c$ \\ \midrule
\endhead
\midrule \multicolumn{7}{r}{Continued on the next page}\\ \endfoot
\bottomrule \endlastfoot
1 & 2 & $0$ & $(4.84, -1.00, -5.86, 2.84)$ & 0.00 & 0.00 & 0.00 \\
1 & 3 & $0$ & $(7.75, -1.01, 0.01)$ & 0.00 & 0.00 & 0.00 \\
1 & 4 & $0$ & $(9.62, -0.39, 0.69, -0.96)$ & 0.00 & 0.00 & 0.00 \\
1 & 5 & $0$ & $(6.81, -2.07, 0.37, 1.30)$ & 0.00 & 0.00 & 0.00 \\
1 & 6 & $0$ & $(-1.32, -7.39, -0.76, 3.63)$ & 0.00 & 0.00 & 0.00 \\
1 & 7 & $S$ & $(1000.54, -613.18, 152.36)$ & -199.38 & -404.99 & -9869.25 \\
2 & 1 & $0$ & $(12.63, -4.01, 1.34)$ & 0.00 & 0.00 & 0.00 \\
2 & 2 & $0$ & $(24.07, -4.00, 0.24)$ & 0.00 & 0.00 & 0.00 \\
2 & 3 & $0$ & $(-2.54)$ & 0.00 & 0.00 & 0.00 \\
2 & 4 & $0$ & $(-5.73, 0.64)$ & 0.00 & 0.00 & 0.00 \\
2 & 5 & $0$ & $(-0.61, -0.10, -0.05, 0.12)$ & 0.00 & 0.00 & 0.00 \\
2 & 6 & $0$ & $(18.90, 0.43, -0.77)$ & 0.00 & 0.00 & 0.00 \\
2 & 7 & $S$ & $(4769.56, -151.27, 37.25)$ & 199.93 & 395.03 & -2258.92 \\
3 & 1 & $0$ & $(-23.65, 8.66, -2.92)$ & 0.00 & 0.00 & 0.00 \\
3 & 2 & $0$ & $(-17.69, -1.45, -1.89, 3.36)$ & 0.00 & 0.00 & 0.00 \\
3 & 6 & $0$ & $(-39.00, -6.97, -1.76)$ & 0.00 & 0.00 & 0.00 \\
3 & 7 & $S$ & $(2285.19, -69.04, 15.39)$ & 199.92 & 396.51 & -1084.54 \\
4 & 1 & $0$ & $(19.07, -5.23, 1.52)$ & 0.00 & 0.00 & 0.00 \\
4 & 2 & $0$ & $(13.77, -2.22)$ & 0.00 & 0.00 & 0.00 \\
4 & 4 & $0$ & $(-2.79, 1.25, -0.32)$ & 0.00 & 0.00 & 0.00 \\
4 & 5 & $0$ & $(8.04, -0.90)$ & 0.00 & 0.00 & 0.00 \\
4 & 6 & $0$ & $(13.38, 0.95)$ & 0.00 & 0.00 & 0.00 \\
4 & 7 & $S$ & $(-2836.76, 99.75, -27.16)$ & 199.93 & 402.75 & 1333.95 \\
5 & 1 & $0$ & $(-27.57, 6.48, -2.07)$ & 0.00 & 0.00 & 0.00 \\
5 & 2 & $0$ & $(-27.41, 4.63)$ & 0.00 & 0.00 & 0.00 \\
5 & 3 & $0$ & $(-0.31, 0.42, 0.07)$ & 0.00 & 0.00 & 0.00 \\
5 & 4 & $0$ & $(5.93, -1.43, 0.92)$ & 0.00 & 0.00 & 0.00 \\
5 & 5 & $0$ & $(-0.09, -0.02, -0.11, 0.32)$ & 0.00 & 0.00 & 0.00 \\
5 & 6 & $0$ & $(19.68, 2.09, 8.86, 4.74)$ & 0.00 & 0.00 & 0.00 \\
5 & 7 & $\tanh$ & $(-17.21, 23.93, -11.47)$ & 178.78 & 204.79 & 78.52 \\
\end{longtable}
\[\boldsymbol\beta^{(1)}=(-624.98, 8785.29, 4222.28, -5296.51, -91.26)^\mathsf{T}.\]
All unlisted edges are zero. A zero entry in the function column means that only the polynomial term is retained.

\subsection*{Layer 2}
\begin{longtable}{rrclrrr}
\caption{Scaled coefficients of layer 2 of the Id--Vd model. All entries use $\eta=0.01$.}\label{tab:idvd-layer2}\\
\toprule $j$ & $i$ & $f$ & $\mathbf a$ & $A$ & $B$ & $c$ \\ \midrule
\endfirsthead
\toprule $j$ & $i$ & $f$ & $\mathbf a$ & $A$ & $B$ & $c$ \\ \midrule
\endhead
\midrule \multicolumn{7}{r}{Continued on the next page}\\ \endfoot
\bottomrule \endlastfoot
1 & 1 & $S$ & $(2.14, 15.92, -8.08)$ & 788.88 & -113.17 & -0.42 \\
1 & 2 & $S$ & $(-99.43, -17.40, 29.36)$ & 797.75 & 2.99 & 5.42 \\
1 & 3 & $S$ & $(14504.72, -2289.65, -681.66)$ & -100.12 & 99.97 & 15634.58 \\
1 & 4 & $\tanh$ & $(9.03, 27.44, 11.85)$ & 748.65 & 104.71 & -14.40 \\
1 & 5 & $\tanh$ & $(8.15, -13.18, 4.04)$ & 397.33 & -195.66 & -7.52 \\
2 & 1 & $S$ & $(-11.62, 5.96, 12.18)$ & 798.89 & -399.19 & -3.04 \\
2 & 2 & $S$ & $(-148.99, -55.06, -16.06)$ & 399.30 & 203.43 & 56.11 \\
2 & 3 & $S$ & $(-228.75, 10.90, -9.06)$ & -810.31 & 389.19 & -25.79 \\
2 & 4 & $\tanh$ & $(-19.74, -41.52, -13.12)$ & 801.91 & 85.78 & -3.33 \\
2 & 5 & $0$ & $(-15.20, 0.69, 2.14, 1.74, 6.03)$ & 0.00 & 0.00 & 0.00 \\
3 & 1 & $\tanh$ & $(26.12, -25.36, -4.98)$ & 395.24 & -204.76 & 12.51 \\
3 & 2 & $S$ & $(87.06, 91.73, -45.69)$ & 798.16 & -4.66 & -10.80 \\
3 & 3 & $S$ & $(870.60, 199.86, -142.61)$ & 200.11 & 95.68 & -452.55 \\
3 & 4 & $\tanh$ & $(191.56, 29.59, -45.87)$ & 200.52 & 1.08 & -137.09 \\
3 & 5 & $\tanh$ & $(6.20, -51.25, -11.05)$ & 797.29 & -400.08 & -1.19 \\
4 & 1 & $S$ & $(7.91, -32.08, -21.71)$ & 799.49 & -96.26 & 7.88 \\
4 & 2 & $S$ & $(-511.23, -159.20, 105.10)$ & 399.08 & 200.18 & 103.05 \\
4 & 3 & $S$ & $(8713.43, -1371.63, -395.18)$ & -100.04 & 99.93 & 9407.30 \\
4 & 4 & $S$ & $(100.49, 57.17, -47.27)$ & -414.81 & -386.38 & -160.91 \\
4 & 5 & $\tanh$ & $(-1.59, -33.15, -6.38)$ & 388.78 & -213.54 & 6.98 \\
\end{longtable}
\[\boldsymbol\beta^{(2)}=(-11477.27, 39.20, 346.24, -7047.41)^\mathsf{T}.\]
All unlisted edges are zero. A zero entry in the function column means that only the polynomial term is retained.

\subsection*{Layer 3}
\begin{longtable}{rrclrrr}
\caption{Scaled coefficients of layer 3 of the Id--Vd model. All entries use $\eta=0.01$.}\label{tab:idvd-layer3}\\
\toprule $j$ & $i$ & $f$ & $\mathbf a$ & $A$ & $B$ & $c$ \\ \midrule
\endfirsthead
\toprule $j$ & $i$ & $f$ & $\mathbf a$ & $A$ & $B$ & $c$ \\ \midrule
\endhead
\midrule \multicolumn{7}{r}{Continued on the next page}\\ \endfoot
\bottomrule \endlastfoot
1 & 1 & $0$ & $(-181.13, 155.17, 231.52, -97.93, -112.70)$ & 0.00 & 0.00 & 0.00 \\
1 & 2 & $0$ & $(50.41, 173.10, 116.99, -140.89, -80.86)$ & 0.00 & 0.00 & 0.00 \\
1 & 3 & $S$ & $(97.28, -133.33, 36.78)$ & -379.03 & 6.33 & 39.62 \\
1 & 4 & $0$ & $(-123.56, 88.17, 15.06, -13.71)$ & 0.00 & 0.00 & 0.00 \\
\end{longtable}
\[\boldsymbol\beta^{(3)}=(72.43)^\mathsf{T}.\]
All unlisted edges are zero. A zero entry in the function column means that only the polynomial term is retained.\endgroup
\section{Analytic identities, provenance and reproducibility}
For either task let $\psi=20\tanh(H/20)$, $z=\tanh(H/20)$ and $a=\sech^2(H/20)$. Then
\begin{equation}
F'(H)=s\cosh(\psi)a>0,\qquad
F''(H)=s[\sinh(\psi)a^2-0.10\cosh(\psi)za].
\end{equation}
For any physical input coordinates $u,v$, the full-function derivatives satisfy
\begin{equation}
I_u=F'(H)H_u,\qquad I_{uv}=F''(H)H_uH_v+F'(H)H_{uv}.
\end{equation}
The main-text iso-current identity follows by implicit differentiation at a simple continuous root. Cancellation of $F'$ does not imply invariance of the crossing when $s$ changes. Grid-linear crossing contrasts above are numerical statistics distinct from these continuous identities. On validation inputs, independent derivative reconstruction has maximum absolute discrepancies 0 for first derivatives and $2.78\times10^{-17}$ A/V$^2$ for the transfer second derivative. This verifies algebra, not derivative-target accuracy. The fitted latent $H$ is dimensionless and is not uniquely a potential, charge or transport state. The bounded readout is imposed by the architecture, not discovery of velocity saturation.

All original evaluators and coefficient JSON files are retained byte-identically in \texttt{source\_data}. The source manifest includes SHA-256 and original paths; device partitions are in \texttt{device\_split\_ids.csv}. The dataset NPZ fingerprint is \texttt{\detokenize{8120d0b8bb0d05b5ba78d8071a5fe4a16892c9eba1450599112d30e06c442576}}. The original source aggregate is \texttt{\detokenize{3a0456ffe475b9595e852909e3a8fa5837b7a2024aa57fe3a2b81dbcabcf52f9}}. The aggregate shown in the machine-readable data manifest is authoritative. The full dataset remains in the project, rather than this lightweight revision bundle. The validation analysis script, all four physical CSV files and checkpoint-backed figure data are included. Reserved-test metrics precede the physical exploration and are not used to select its hypotheses.

The source manuscript's historical error metrics use a different contract; some values labeled test were validation values. The merged manuscript preserves the original values and figure annotations while stating the discrepancy. All historical source figures, including the schematic literature FoM distributions, are retained in the merged main manuscript. Their provenance limits are stated beside the displays; they are not a matched benchmark for the signed symbolic formulas. Full TCAD version, generation settings for all seven slices, temperature, calibration and width conventions still require author confirmation. A representative historical deck alone does not establish those details. Public release, funding, competing interests and journal formatting also require author-provided facts before submission. No CV symbolic model, experimental calibration or SPICE qualification is claimed here.

\section{Retained joint-source representation, statistics and ranking summary}
This section preserves the detailed source-stage expression and descriptive tables while the main text uses a single layer definition and shared physical-current chain rule. Historical source data use a different output/sampling contract from the signed compact branches. Normalization always denotes an affine coordinate $(x-a)/b$; source coefficients retain their actual original input ordering and scales.
\subsection{Source input and output statistics}
\begin{table}[t]
\centering
\caption{Retained source input statistics on the raw scale. The thickness unit is corrected to micrometres: 0.029 corresponds to 29 nm. This descriptive table does not define the compact-model normalizers.}
\label{tab:input_stats}
\scriptsize
\setlength{\tabcolsep}{3pt}
\begin{tabular}{l l r r r}
\hline
Category & Parameter & Mean & Std. dev. & Variance \\
\hline
Structure & $t_{\mathrm{AlGaN}}$ ($\mu$m; raw) & 0.029 & 0.011 & $1.237 \times 10^{-4}$ \\
material & $X_{\mathrm{AlGaN}}$ & 0.250 & 0.070 & $4.912 \times 10^{-3}$ \\
Geometry & $L_{\mathrm{sg}}$ ($\mu$m) & 2.758 & 0.557 & $3.104 \times 10^{-1}$ \\
Geometry & $L_g$ ($\mu$m) & 2.085 & 0.696 & $4.855 \times 10^{-1}$ \\
Geometry & $L_{\mathrm{gd}}$ ($\mu$m) & 4.663 & 1.056 & $1.115 \times 10^{0}$ \\
Bias & $V_g$ (V) & -4.452 & 3.104 & $9.640 \times 10^{0}$ \\
\hline
\end{tabular}
\end{table}
\begin{table}[t]
\centering
\caption{Statistical information of the output data on the raw scale}
\label{tab:output_stats}
\scriptsize
\setlength{\tabcolsep}{4pt}
\resizebox{\textwidth}{!}{\begin{tabular}{l c c c c c}
\hline
Parameter & Mean & Standard deviation & Variance & Minimum & Maximum \\
\hline
Id (IdVg) & $1.119157\times10^{-2}$ & $1.179918\times10^{-2}$ & $1.392208\times10^{-4}$ & $-3.219200\times10^{-15}$ & $4.775668\times10^{-2}$ \\
Id (IdVd) & $8.974467\times10^{-2}$ & $8.923834\times10^{-2}$ & $7.963481\times10^{-3}$ & $-1.515952\times10^{-2}$ & $6.352053\times10^{-1}$ \\
gm (gmVg) & $2.047146\times10^{-3}$ & $2.795549\times10^{-3}$ & $7.815095\times10^{-6}$ & $-3.598130\times10^{-3}$ & $2.173990\times10^{-2}$ \\
dgm (dgmVg) & $-4.826283\times10^{-6}$ & $2.573874\times10^{-4}$ & $6.624828\times10^{-8}$ & $-1.236430\times10^{-3}$ & $2.064870\times10^{-3}$ \\
\hline
\end{tabular}}
\end{table}
\subsection{Source recurrence and masked hybrid expansion}
\begin{equation}
h^{(1)}_{p}
=
\sum_{i=1}^{7}\phi^{(1)}_{p,i}(\tilde{x}_i),
\qquad p=1,\dots,24,
\end{equation}
\begin{equation}
h^{(2)}_{q}
=
\sum_{p=1}^{24}\phi^{(2)}_{q,p}(h^{(1)}_p),
\qquad q=1,\dots,12,
\end{equation}
\begin{equation}
h^{(3)}_{r}
=
\sum_{q=1}^{12}\phi^{(3)}_{r,q}(h^{(2)}_q),
\qquad r=1,\dots,24,
\end{equation}
\begin{equation}
\hat{M}
=
\sum_{r=1}^{24}\phi^{(4)}_{1,r}(h^{(3)}_r).
\label{eq:kan_recursive}
\end{equation}
\begin{equation}
\hat{M}(\tilde{\mathbf{x}})
=
\sum_{r=1}^{24}
\phi^{(4)}_{1,r}
\left(
\sum_{q=1}^{12}
\phi^{(3)}_{r,q}
\left(
\sum_{p=1}^{24}
\phi^{(2)}_{q,p}
\left(
\sum_{i=1}^{7}
\phi^{(1)}_{p,i}(\tilde{x}_i)
\right)
\right)
\right).
\label{eq:kan_full}
\end{equation}
\begin{equation}
h^{(0)}_p
=
\sum_{i=1}^{7}
\psi^{\mathrm{pr}}_{0,i,p}(\tilde{x}_i),
\qquad
p=1,\ldots,24,
\end{equation}
\begin{equation}
h^{(1)}_q
=
\sum_{p=1}^{24}
\psi^{\mathrm{pr}}_{1,p,q}(h^{(0)}_p),
\qquad
q=1,\ldots,12,
\end{equation}
\begin{equation}
h^{(2)}_r
=
\sum_{q=1}^{12}
\psi^{\mathrm{pr}}_{2,q,r}(h^{(1)}_q),
\qquad
r=1,\ldots,24,
\end{equation}
\begin{equation}
\hat{M}(\tilde{\mathbf{x}})
=
\sum_{r=1}^{24}
\psi^{\mathrm{pr}}_{3,r,0}(h^{(2)}_r).
\label{eq:hybrid_symbolic_kan_recursive}
\end{equation}
\begin{equation}
\hat{M}(\tilde{\mathbf{x}})
=
\sum_{r=1}^{24}
\psi^{\mathrm{pr}}_{3,r,0}
\left(
\sum_{q=1}^{12}
\psi^{\mathrm{pr}}_{2,q,r}
\left(
\sum_{p=1}^{24}
\psi^{\mathrm{pr}}_{1,p,q}
\left(
\sum_{i=1}^{7}
\psi^{\mathrm{pr}}_{0,i,p}(\tilde{x}_i)
\right)
\right)
\right).
\label{eq:hybrid_symbolic_kan}
\end{equation}
Here $\tilde{x}_i$ is the source's normalized input in its original order, not the compact coefficient-table input order. The source recurrence uses 24/12/24 hidden nodes. In the hybrid form, $\psi^{\rm pr}_{\ell,i,j}(u)=\chi_{\ell,i,j}\psi_{\ell,i,j}(u)$ with binary mask $\chi$; retained edges are elementary or numerical B-spline functions. The source raw output is the log-current before the forward clamp. The source representation has 116 symbolic and 639 numerical edges. Full edge expansions were linked in the original manuscript to \url{https://github.com/PickleFermi/GaNHEMT_KAN}; availability of particular files has not been newly verified.
\subsection{Retained ranking table}
\begin{table}[t]
\centering
\caption{FoM ranking consistency on the external \texttt{parameterpred} set.}
\label{tab:fom_rank_consistency}
\begin{tabular}{llccc}
\hline
Model & FoM & Spearman $\rho$ & Top-10\% overlap (\%) & Rank MAE (\%) \\
\hline
MLP & $V_{th}$ & 0.946 & 80.0 & 6.97 \\
MLP & $R_{on}$ & 0.963 & 75.0 & 6.09 \\
MLP & $I_{d,\max}$ & 0.997 & 100.0 & 1.60 \\
MLP & $g_{m,\max}$ & 0.735 & 70.0 & 16.83 \\
Sobolev-KAN & $V_{th}$ & 0.998 & 95.0 & 1.23 \\
Sobolev-KAN & $R_{on}$ & 0.999 & 95.0 & 0.85 \\
Sobolev-KAN & $I_{d,\max}$ & 1.000 & 100.0 & 0.27 \\
Sobolev-KAN & $g_{m,\max}$ & 0.995 & 95.0 & 2.12 \\
\hline
\end{tabular}
\end{table}

\subsection{Historical provenance and interpretation ledger}
All original source figure assets are retained byte-identically. The merged main manuscript includes every published-source figure panel, both branch figures and the extra pre-sparsification scatter asset. SVG versions, previews and grayscale variants remain in the package as alternate renderings of the same results. The figure-retention JSON records source archive, original path, displayed target and SHA-256 equality.

The original before-sparsification MSE triplet $6.0737\times10^{-8}/2.4459\times10^{-7}/1.2316\times10^{-7}$ is validation in its exported summary although described as test in the original abstract/table. The actual exported test triplet is $5.380328\times10^{-8}/2.468418\times10^{-7}/1.258872\times10^{-7}$. This discrepancy is retained explicitly, without manufacturing a reconciled split. Historical FoM boxes for the literature ANN are schematic distributions; transfer-current RMSE is a proxy in its maximum-transconductance panel. Historical demanding-condition and robust-ablation images have incomplete checkpoint/configuration provenance. No such panel is assigned to the new compact-formula acceptance result.

Original model data, equations, protocol and coefficient files are not changed to reconcile prose. The merged bibliography contains all 29 original entries plus the branch's added polarization reference; shared sources appear once with the original keys. Existing key names are identifiers and can contain an earlier online year than the final journal issue year.

\section{Constant-current threshold formula and physical diagnostics}
\subsection{Threshold labels and frozen evaluation}

The threshold label is the gate coordinate at the $+1\,\mu$A crossing of PCHIP applied to each original signed-current transfer sweep, at $V_d=1$ or 10 V. The sampled gate range is $-9.5:0.5:1$ V. Device partitions remain 1,597/200/200; extractable validation and test labels number 345 and 328, respectively. The test partition contains 400 curves from 200 devices, of which 72 are left-censored. The exact-error set spans 165 devices. No exact threshold is assigned to a censored curve. Errors quantify agreement with the PCHIP extraction label, separately from the underlying TCAD acquisition resolution.

Vth training uses 2,641 extractable training roots and fixed-training-scale voltage MSE, with equal total weight per device. The selected cubic-spline teacher has widths $6$--$4$--$2$--$1$ and five intervals. Stage budgets are 4,000 teacher, 1,200 L1, 1,500 recovery and 5,000 symbolic updates; the selected L1 coefficient is $10^{-4}$. Symbolic refinement uses original threshold labels without derivative or teacher-fidelity terms. Validation-based complexity selection and all stage settings are retained in \texttt{training\_protocol.json}.

The formula was frozen before test evaluation. Validation RMSE is 22.25 mV; test RMSE is 21.67 mV, MAE 15.46 mV, mean signed error $-1.94$ mV and maximum absolute error 86.60 mV. The 1,000-resample device-bootstrap 95\% RMSE interval is 19.05--24.53 mV, conditional on the fixed formula. The $V_d=1$ and 10 V test subsets contain 165 and 163 curves. No prespecified Vth acceptance gate is recorded; these are frozen-formula accuracy results. The selected candidate and checksums are retained in \texttt{source\_data/vth/frozen\_reference}.

\subsection{Complete affine-folded threshold expression}

The effective input is $\mathbf x=(t_{\rm AlGaN},X_{\rm AlGaN},L_{\rm sg},L_g,L_{\rm gd},V_d)$, with lengths in $\mu$m and voltages in V. The seventh-coordinate API compatibility path ignores query $V_g$: it is the solved threshold output. Each coordinate follows $q_i=(x_i-a_i)/b_i$. The nominal centers and scales correspond to

\[
\mathbf q=\left(\frac{1000t-30}{15},\frac{X-0.25}{0.10},\frac{L_{\rm sg}-2.75}{0.75},L_g-2,\frac{L_{\rm gd}-4}{2},\frac{V_d-5.5}{4.5}\right).
\]

Tables below print 10 significant digits; the full stored precision is retained in \texttt{exact\_folded\_formula.json} and \texttt{coefficients.csv}. The independent \texttt{paper\_formula.py} evaluator uses only NumPy. With $U_j$ and $W_k$ as in main Eq. (9), each layer sums the listed edges plus its node bias. The coefficient vector lists powers $u^1,u^2,\ldots$ in ascending order; there is no edge constant term. A dash means the nonlinear term is absent; $S$ denotes SiLU. This Vth convention directly uses $E(u)=\sum_ra_ru^r+cS(Au+B)$, without the current formulas' $\eta$ factors. The final-layer bias is the output offset and its two edges are $G_1,G_2$. Only the 33 listed edges are active.

\begin{table}[htbp]\centering\footnotesize
\caption{Vth affine normalization in raw input units. Input order follows the six-coordinate vector.}\label{tab:vth_norm}
\begin{tabular}{rrr}
\toprule
Input & $a_i$ & $b_i$\\\midrule
1 & $0.0300000007$ & $0.01500000038$\\
2 & $0.25$ & $0.09999999139$\\
3 & $2.75$ & $0.7500000119$\\
4 & $2$ & $1.000000021$\\
5 & $4$ & $2.000000042$\\
6 & $5.5$ & $4.499999881$\\
\bottomrule\end{tabular}
\end{table}

\begin{table}[htbp]\centering\footnotesize
\caption{Affine-folded Vth node biases, including the final output offset in V.}\label{tab:vth_bias}
\begin{tabular}{rrr}
\toprule
Layer & Node & Bias\\\midrule
1 & 1 & $-0.5720814479$\\
1 & 2 & $-0.4642626376$\\
1 & 3 & $0.4003801604$\\
1 & 4 & $0.0002597191616$\\
2 & 1 & $-0.139601267$\\
2 & 2 & $81.46937595$\\
3 & 1 & $-4.938829978$\\
\bottomrule\end{tabular}
\end{table}

\begin{table}[htbp]\centering\footnotesize
\caption{Vth layer 1: all retained edges. Polynomial coefficients are ordered by ascending power.}\label{tab:vth_edges1}
\resizebox{\textwidth}{!}{\begin{tabular}{rrlrrrr}
\toprule
$j$ & $i$ & $(a_1,\ldots,a_d)$ & $f$ & $A$ & $B$ & $c$\\\midrule
1 & 1 & $(-0.4720096988, 0.2408487993, 0.168739379)$ & -- & -- & -- & --\\
1 & 2 & $(-0.4989362068, 0.2523687977, -0.09869930829)$ & -- & -- & -- & --\\
1 & 3 & $(-7.871183883\times10^{-5})$ & -- & -- & -- & --\\
1 & 4 & $(-0.04320729137, -0.0006219631127, -0.03561488546, 0.03982150427)$ & -- & -- & -- & --\\
1 & 5 & $(7.290201723\times10^{-5})$ & -- & -- & -- & --\\
1 & 6 & $(0.03894990046)$ & -- & -- & -- & --\\
2 & 1 & $(-0.5954249197, 0.170649588)$ & -- & -- & -- & --\\
2 & 2 & $(-0.5748632299, 0.03976412844)$ & -- & -- & -- & --\\
2 & 3 & $(0.0005215290018)$ & -- & -- & -- & --\\
2 & 4 & $(0.1076322377, -0.005189393383, 0.02620638223, -0.03612607271)$ & -- & -- & -- & --\\
2 & 5 & $(-0.0004417459109)$ & -- & -- & -- & --\\
2 & 6 & $(-0.06563973455)$ & -- & -- & -- & --\\
3 & 1 & $(0.4922306834, -0.09744674774, 0.23523754)$ & -- & -- & -- & --\\
3 & 2 & $(0.08111023995, 0.07056092989, -0.1619087026, -0.3577095444)$ & -- & -- & -- & --\\
3 & 3 & $(0.0005102247529)$ & -- & -- & -- & --\\
3 & 4 & $(0.1677971455, -0.06516240301, 0.01565401064)$ & -- & -- & -- & --\\
3 & 5 & $(-0.0007878874498)$ & -- & -- & -- & --\\
3 & 6 & $(-0.08586210116)$ & -- & -- & -- & --\\
4 & 1 & $(-0.9012489405, -0.2208890518, 0.2855616816)$ & -- & -- & -- & --\\
4 & 2 & $(-0.4980973537, 0.2093728681, -0.2588401819, -0.2390334128)$ & -- & -- & -- & --\\
4 & 4 & $(0.1585888978, -0.08515964066, 0.02845491657)$ & -- & -- & -- & --\\
4 & 5 & $(-0.0006578316016)$ & -- & -- & -- & --\\
4 & 6 & $(-0.09179167582)$ & -- & -- & -- & --\\
\bottomrule\end{tabular}}
\end{table}

\begin{table}[htbp]\centering\footnotesize
\caption{Vth layer 2: all retained edges. Polynomial coefficients are ordered by ascending power.}\label{tab:vth_edges2}
\resizebox{\textwidth}{!}{\begin{tabular}{rrlrrrr}
\toprule
$j$ & $i$ & $(a_1,\ldots,a_d)$ & $f$ & $A$ & $B$ & $c$\\\midrule
1 & 1 & $(-0.3515082535, 0.06493244761, 1.047246506, -0.06225301525, -0.5317924011)$ & -- & -- & -- & --\\
1 & 2 & $(0.6054997893, 0.1102807898)$ & -- & -- & -- & --\\
1 & 3 & $(0.1014630337, 0.1727952155, -0.4357646347, -0.1245561317, 0.1938595779)$ & -- & -- & -- & --\\
1 & 4 & $(0.5969292972, 0.2637967816, -0.394051801, -0.2153825257, 0.1970630818)$ & -- & -- & -- & --\\
2 & 1 & $(-43.97081754, -0.9583018834, -0.1447541349)$ & $S$ & $-1.99273169$ & $4.018338203$ & $-20.73474893$\\
2 & 2 & $(-0.5255054673, 0.02189305673, 0.1922625396)$ & -- & -- & -- & --\\
2 & 3 & $(0.2831481053, -0.01629026064, 0.092028239)$ & -- & -- & -- & --\\
2 & 4 & $(0.08351805406, 0.2226098963, -0.1911933727, 0.05083605902)$ & -- & -- & -- & --\\
\bottomrule\end{tabular}}
\end{table}

\begin{table}[htbp]\centering\footnotesize
\caption{Vth layer 3: all retained edges. Polynomial coefficients are ordered by ascending power.}\label{tab:vth_edges3}
\resizebox{\textwidth}{!}{\begin{tabular}{rrlrrrr}
\toprule
$j$ & $i$ & $(a_1,\ldots,a_d)$ & $f$ & $A$ & $B$ & $c$\\\midrule
1 & 1 & $(1.37793981, -1.348486039, 1.054421821)$ & $S$ & $-8.076761246$ & $-2.117125034$ & $0.2393525416$\\
1 & 2 & $(-3.051911178, 0.03201466065, 0.7607957654, -0.255818567)$ & -- & -- & -- & --\\
\bottomrule\end{tabular}}
\end{table}

The affine rewrite is algebraically equivalent and does not refit any coefficient. Its validation maximum difference is $1.12\times10^{-13}$ V; evaluating the 10-significant-digit tables differs by at most $1.67\times10^{-8}$ V. The constant $-4.93882998$ results from folding offsets and is not separately identifiable as a flat-band voltage. Evaluation accuracy is established on the sampled geometry grid and the two drain-bias slices for extractable thresholds. The provided evaluator does not enforce domain checks; the original final inference interface contains those checks.

\subsection{Checkpoint function trees}

Figure S1 preserves the complete KAN-style edge-function display, following the edge visualization used in Liu et al. (2024), cited in the main text. It is drawn from the actual L1-stage and pruning-recovery checkpoints, with training-domain edge functions. The 33 retained edges match the final symbolic mask. The vector PDF/SVG and 600 dpi PNG, color and grayscale previews, sampling NPZ and provenance JSON are all included in \texttt{source\_data/vth}. The graph's checkpoint affine readout is folded into the final voltage recurrence; latent edge ordinates need not be voltages.

\begin{figure}[htbp]\centering
\includegraphics[width=\textwidth,height=0.70\textheight,keepaspectratio]{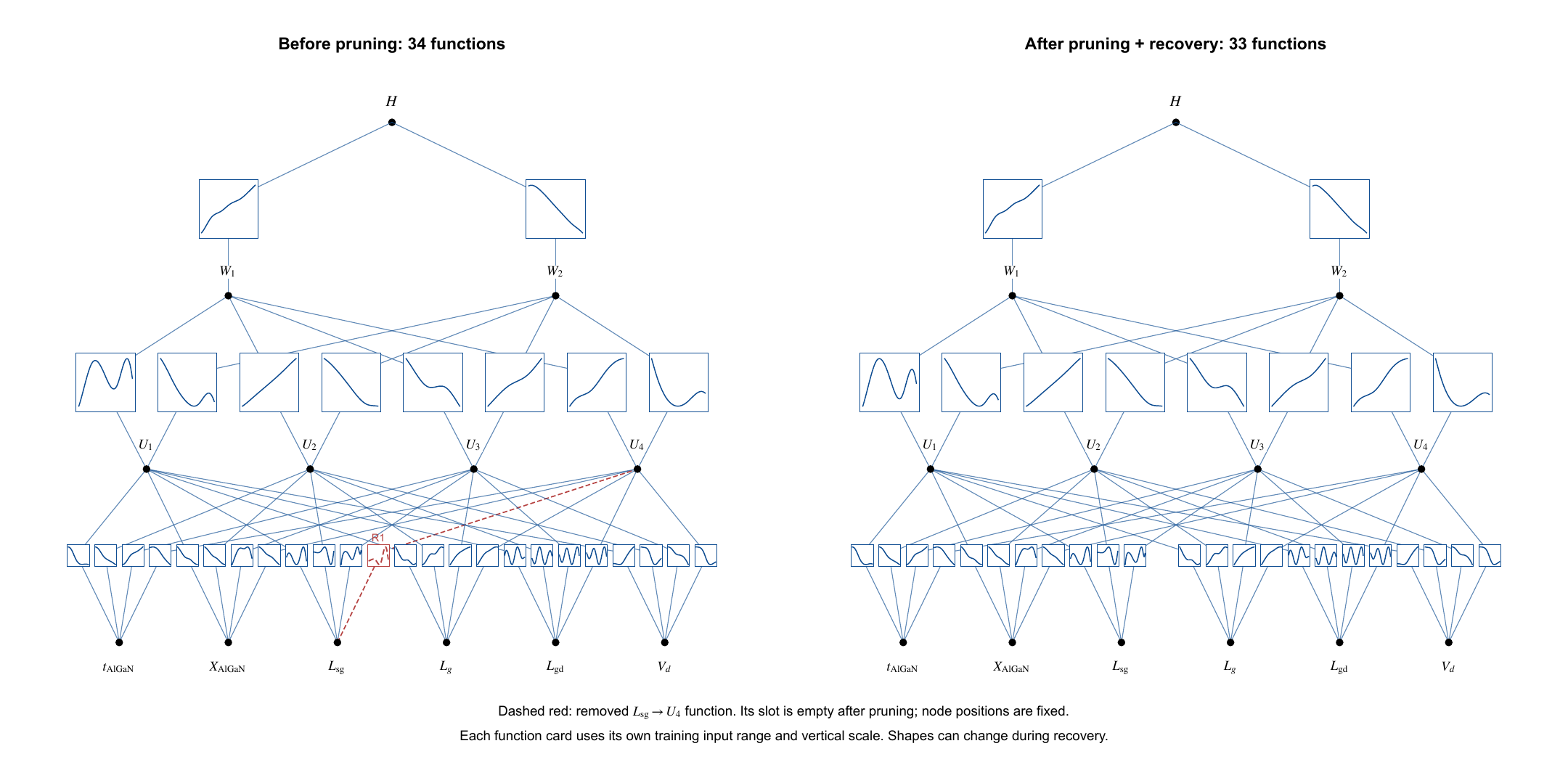}
\caption{Complete checkpoint-derived Vth function trees before and after pruning. Every retained edge function and the removed source-access edge are displayed. The accompanying vector file supports inspection at full size.}\label{fig:vth_trees}
\end{figure}

\subsection{Matched contrasts and interaction diagnostic}

All geometry contrasts use validation devices only, with the other four descriptors and drain bias exactly matched. Table S20 reports adjacent-level changes at $V_d=10$ V. Pairs can share devices and the physical increments differ, so the table is not a unit-free importance ranking. Material-parameter shifts are resolved at the V scale. The sub-mV access-length label shifts and the gate-length contrast are retained as diagnostics rather than precision claims below the model's overall error.

\begin{table}[htbp]\centering\footnotesize
\caption{Matched validation threshold shifts at drain bias 10 V; both shifts use the stated unit.}\label{tab:vth_matched}
\begin{tabular}{lrrrr}
\toprule
Parameter increase & Pairs & Unit & PCHIP & Formula\\\midrule
$t+10$ nm & 15 & V & $-2.1371$ & $-2.1236$\\
$X+0.05$ & 18 & V & $-1.2573$ & $-1.2641$\\
$L_{\rm sg}+0.5\,\mu$m & 14 & mV & $+0.1029$ & $+0.1416$\\
$L_g+0.5\,\mu$m & 10 & mV & $+4.8239$ & $+19.5408$\\
$L_{\rm gd}+1\,\mu$m & 17 & mV & $+0.0112$ & $-0.2544$\\
\bottomrule\end{tabular}
\end{table}

The auxiliary pure-additive diagnostic has 20 parameters: an intercept and arbitrary level-specific univariate effects across the six inputs. Adding $t_{\rm nm}X$ gives 21 parameters. Both use training labels and the same 345 validation labels; RMSEs are 446.0 and 82.8 mV. The interaction coefficient is approximately $-0.8781$ V/(nm$\cdot$unit mole fraction). No fully observed adjacent thickness/composition four-corner rectangle is available in validation, so this diagnostic establishes predictive nonadditivity rather than directly validating pointwise mixed derivatives. The coefficient does not uniquely determine polarization charge, dielectric constant, gate barrier or band offset.

For the classical reference in main Eq. (11), $\phi_B$ is a voltage, $\Delta E_C$ an energy, $C_b$ a capacitance per unit area and $t$ is in metres. The conventional-HEMT relation follows from Eq. (4) of Zhou et al. after removing the ferroelectric contribution. Their thresholds use linear extrapolation. The MOS comparison is $V_{\rm th}^{\rm MOS}=V_{\rm FB}+2\phi_F+|Q_{\rm dep}|/C_{\rm ox}$, with $|Q_{\rm dep}|=\sqrt{4q\varepsilon_sN_A\phi_F}$, as derived in Hu's Chapter 5. The present input set varies neither temperature nor $N_A$, and supplies no test of those dependences. References are given in the main bibliography.

For 170 validation devices with extractable thresholds at both drain biases, all PCHIP shifts from 1 to 10 V are negative. Their median shift is $-10.31$ mV, compared with $-34.13$ mV for the formula; 35 formula shifts have the opposite sign. The constant-current finite-difference coefficient $-[V_{\rm th}(10)-V_{\rm th}(1)]/9$ has medians of 1.15 and 3.79 mV/V. Reserved-test paired-shift RMSE is 37.63 mV over 163 devices. Single-threshold accuracy therefore supports the direct threshold task; these drain differences do not establish precision DIBL extraction or a microscopic barrier-lowering mechanism. All pair records and auxiliary diagnostic coefficients are retained unchanged.
\end{document}